\documentclass[pdflatex,iicol,sn-mathphys-num]{sn-jnl}

\usepackage{graphicx}%
\usepackage{multirow}%
\usepackage{amsmath,amssymb,amsfonts}%
\usepackage{amsthm}%
\usepackage{mathrsfs}%
\usepackage[title]{appendix}%
\usepackage{xcolor}%
\usepackage{textcomp}%
\usepackage{manyfoot}%
\usepackage{booktabs}%
\usepackage{algorithm}%
\usepackage{algorithmicx}%
\usepackage{algpseudocode}%
\usepackage{listings}%
\usepackage{tabularx}
\usepackage{adjustbox}

\theoremstyle{thmstyleone}%
\theoremstyle{thmstyletwo}%

\theoremstyle{thmstylethree}%

\begin{document}

\title[Article Title]{Studies on clustering of dynamical dark energy}







\author[1,2]{\fnm{Yunliang} \sur{Ren}}
\author*[1]{\fnm{Hoernisa} \sur{Iminniyaz}}\email{wrns@xju.edu.cn}
\author*[2]{\fnm{Xiaofeng} \sur{Yang}}\email{xfyang@henu.edu.cn}
\author[2]{\fnm{Xuwei} \sur{Zhang}}
\author[2,3]{\fnm{Jianfeng} \sur{Meng}}

\affil[1]{\orgdiv{School of Physics Science and Technology}, \orgname{Xinjiang University},  \city{Urumqi}, \postcode{830017}, \country{China}}
\affil[2]{\orgdiv{School of Physics and Electronics}, \orgname{Henan University},  \city{Kaifeng}, \postcode{475004}, \country{China}}
\affil[3]{\orgdiv{School of Physics and Astronomy}, \orgname{China West Normal University}, \city{Nanchong}, \postcode{637002}, \country{China}}


\abstract{
Recent results from the Dark Energy Spectroscopic Instrument (DESI) suggest that the dark energy equation of state may evolve, 
motivating a test of its clustering properties. 
We use the Chevallier--Polarski--Linder (CPL) parametrization and the parameterized post-Friedmann (PPF) framework 
for dark energy perturbations, 
exploring the rest-frame sound speed with uniform priors on $c_s^2$ and $\log_{10}c_s^2$ and considering the limiting case $c_s^2=0$. 
The main data combination includes Planck primary cosmic microwave background (CMB) data, 
the joint CMB lensing likelihood from the Atacama Cosmology Telescope (ACT) DR6 and Planck PR4, 
PantheonPlus supernovae, DESI DR2 baryon acoustic oscillation (BAO) data, and Weyl potential measurements. 
Alternative combinations include DES-Dovekie supernovae and a late-time combination with cosmic chronometer (CC) data. 
For the full data combination, the uniform $c_s^2$ prior gives an almost featureless posterior, 
while the logarithmic prior yields a broad non-Gaussian distribution with greater weight at larger $c_s^2$, 
although small values remain allowed. 
Model comparison indicates that the improvement over the standard $\Lambda$ cold dark matter ($\Lambda$CDM) model 
arises mainly from allowing the CPL equation of state to evolve, 
whereas introducing the sound speed as an additional free parameter provides no consistent advantage over smooth $w_0w_a$CDM. 
Overall, current observations leave the clustering properties of dynamical dark energy only weakly constrained, 
with no clear determination of a characteristic sound speed and no statistically compelling indication of substantial dark energy clustering.
}




\maketitle


\section{Introduction}

Observations of Type Ia supernovae first provided evidence for the accelerated expansion of the Universe 
and changed our understanding of its late-time evolution 
\citep{Riess1998_acceleration,Perlmutter1999_acceleration}. 
Within general relativity (GR), the simplest explanation for cosmic acceleration is to introduce a cosmological constant $\Lambda$, 
which, together with cold dark matter, forms the basis of the standard $\Lambda$CDM cosmological model. 
The $\Lambda$CDM model provides a good description of a broad range of cosmological observations, as exemplified by the Planck measurements 
\citep{Planck2020_LCDM}. 
Nevertheless, the physical origin of the cosmological constant remains unclear. 
If it is interpreted as vacuum energy, 
its observed scale is difficult to reconcile with conventional estimates of vacuum contributions in quantum field theory, 
giving rise to the cosmological constant problem 
\citep{Weinberg1989_CCproblem,Carroll2001_CCproblem}. 
A related issue is the cosmic coincidence problem, namely why the matter and dark energy densities are of comparable magnitude 
at the present epoch despite their different evolution with cosmic expansion 
\citep{PeeblesRatra2003_coincidence}. 
These issues have also motivated the study of dynamical dark energy,  
in which the dark energy component is allowed to evolve with time 
\citep{Copeland2006_dynamicalDE}.

Dark energy may also exhibit perturbations, which can affect the matter power spectrum
\citep{SaponeKunzAmendola2010_DEclustering}
and the large-scale anisotropies of the cosmic microwave background (CMB)
\citep{WellerLewis2003_DEperturbations}.
In a fluid description, the equation of state and the sound speed are commonly used to characterize dark energy
at the level of linear perturbations, with the sound speed $c_s^2$ defined in the fluid rest frame
through the relation between pressure and density perturbations
\citep{BeanDore2004_DEperturbations}.
For the commonly adopted case $c_s^2=1$, dark energy perturbations are suppressed
on sub-horizon scales and make little contribution to clustering.
For sufficiently small sound speed, by contrast, these perturbations can become non-negligible
on such scales and affect structure formation. 
The correlation between the integrated Sachs--Wolfe effect and galaxies has been proposed
as a probe of the large-scale clustering of dark energy
\citep{HuScranton2004_DEclustering}.
Dark energy perturbations have been incorporated into $N$-body simulations
\citep{Dakin2019_NbodyDE}. 
Their effects have been investigated through the nonlinear Rees--Sciama effect
and weak gravitational lensing
\citep{Hassani2021_CDEobservables}. 
Machine-learning methods and emulators have been developed to distinguish or model
the effects of clustering dark energy
\citep{Chegeni2024_Clusternets,NouriZonoz2025_CDEemulator}. 
Early analyses combining CMB, Type Ia supernova, and galaxy-clustering data
found the dark energy sound speed to be only weakly constrained
\citep{Xia2008_DEsoundspeed}. 
The Planck analysis likewise found no significant constraint on the sound speed.
As $w$ approaches $-1$, dark energy perturbations are suppressed,
which further weakens the constraint on $c_s^2$
\citep{Planck2016_DEperturbations}.

More recently, baryon acoustic oscillation (BAO) measurements from Data Release 2 (DR2)
of the Dark Energy Spectroscopic Instrument (DESI)
have provided new constraints on dynamical dark energy. 
When combined with CMB and Type Ia supernova data,
the DESI Collaboration reported a preference for a time-evolving dark energy equation of state over $\Lambda$CDM,
with the significance depending on the supernova sample adopted
\citep{DESI2025_DR2cosmology}. 
A commonly used description of such an evolution is the Chevallier--Polarski--Linder (CPL) parametrization,
specified by the present-day value $w_0$ of the equation of state and an evolution parameter $w_a$.
The $\Lambda$CDM limit is recovered for $w_0=-1$ and $w_a=0$
\citep{ChevallierPolarski2001_CPL,Linder2003_CPL}.  
The DESI DR2 analysis favours the region $w_0>-1$ and $w_a<0$,
while analyses based on both parametric and non-parametric descriptions
have also found a preference for an evolution that crosses $w=-1$
\citep{Lodha2025_DESIextended,Gu2025_DESIDDE}.
For parametrized dark energy models that allow such a crossing,
the parameterized post-Friedmann (PPF) description provides a way to treat dark energy perturbations
while preserving energy and momentum conservation
\citep{FangHuLewis2008_PPF}. 
A recent analysis combining DESI DR2 BAO, Planck 2018 CMB and Union3 supernova data
found the dark energy sound speed to remain unconstrained in constant-$w$ models,
whereas a time-varying $w_0w_a$ equation of state yielded a meaningful constraint on $c_s^2$. 
This result reflects the breaking of the degeneracy between $(1+w)$ and $c_s^2$
\citep{Yang2026_CDEsoundspeed}. 
A recent study also examined the growth rate of matter fluctuations
in smooth and clustering dark energy models described by the CPL parametrization. 
The study used cosmic chronometer (CC) data to constrain the background evolution 
and subsequently considered DESI DR2 BAO data together with correlated CMB priors 
\citep{CortesBatista2025_CDEgrowth}.
These results motivate a direct test of whether the dynamical dark energy suggested by current data
also exhibits observable clustering.
We adopt the CPL parametrization for the background evolution
and treat dark energy perturbations within the PPF framework.

This raises the question of how well current observations can constrain dark energy clustering. 
In this work, we use current cosmological observations to test the clustering properties of CPL dynamical dark energy. 
We examine how the posterior distribution of the dark energy sound speed changes
with the adopted prior and observational data.  
We use CMB data from Planck, together with CMB lensing measurements from
the Atacama Cosmology Telescope (ACT) Data Release 6 (DR6) and Planck,
Type Ia supernova data from Pantheon+ and the Dovekie reanalysis of the
Dark Energy Survey (DES) five-year supernova sample (DES-Dovekie),
DESI DR2 BAO measurements, measurements of the Weyl potential evolution
from DES Year 3,
and CC measurements of $H(z)$. 
We consider analyses combining CMB and late-time observations,
as well as analyses based on late-time observations alone. 
For the clustering analysis, we adopt both a uniform prior on $c_s^2$
and a uniform prior on $\log_{10}c_s^2$.
For the $w_0w_a$CDM model, we fix $c_s^2=1$,
corresponding to the conventional smooth dark energy treatment
\citep{Planck2016_DEperturbations}. 
We also examine the limit $c_s^2=0$. 
Recent work has considered a unified dark fluid with a vanishing rest-frame sound speed,
in which the same fluid is responsible for accelerated expansion and can also cluster like cold matter
\citep{KouLewis2026_nullsoundspeed}. 
In contrast, we retain dark matter and dark energy as separate components
and consider $c_s^2=0$ only as the limiting value of the dark energy sound speed. 
Through these analyses, we aim to assess whether current observations are sensitive to dark energy clustering,
how this sensitivity changes with the sound speed prior and observational data,
and whether allowing dark energy clustering affects the inferred growth of cosmic structure. 
The remainder of this paper is organized as follows. 
Section~2 introduces the CPL dynamical dark energy model and the PPF description of dark energy perturbations. 
Section~3 describes the observational data and analysis and presents the results. 
Section~4 summarizes our conclusions.

\section{Theoretical model}

In the standard $\Lambda$CDM model, cosmic acceleration is attributed to a cosmological constant with an equation of state $w=-1$.
A simple extension is to allow the dark energy equation of state to differ from $-1$,
while a more general possibility is that it evolves with time.
Parameterized descriptions of $w$ provide a convenient way to explore such departures from $\Lambda$CDM
without assuming a specific physical model for dark energy
\citep{FriemanTurnerHuterer2008_DEreview}.
Among them, the CPL parametrization provides a simple two-parameter description
of a time-dependent equation of state and includes $\Lambda$CDM as a limiting case.
It provides a simple framework for confronting dynamical dark energy with cosmological observations.

Specifying $w(a)$ is not sufficient to determine the evolution of dark energy perturbations.
Their behaviour also depends on the relation between pressure and density perturbations,
which can be characterized by the rest-frame sound speed $c_s^2$
\citep{SaponeKunzAmendola2010_DEclustering}.
Treating the time-dependent equation of state and the sound speed together
allows both cosmic expansion and dark energy clustering to be investigated within a common framework.
In this work, we adopt the CPL parametrization for $w(a)$ and use the PPF prescription to describe dark energy perturbations.

\subsection{Dynamical dark energy}

We consider a spatially flat FLRW universe, for which the expansion rate is governed by the Friedmann equation
\begin{equation}
    H^2(a)=\frac{8\pi G}{3}\rho_{\rm tot}(a),
    \label{eq:friedmann}
\end{equation}
where $H=\dot{a}/a$ is the Hubble parameter and $\rho_{\rm tot}$ denotes the total energy density of the cosmological components.
For dynamical dark energy, the equation of state $w= p_{\rm de}/\rho_{\rm de}$ is allowed to vary with time.
In this work, we describe this evolution using the CPL parametrization
\begin{equation}
    w(a)=w_0+w_a(1-a),
    \label{eq:CPL}
\end{equation}
where $w_0$ is the present-day value of the dark energy equation of state and $w_a$ characterizes its variation with the scale factor.
The $\Lambda$CDM limit corresponds to $w_0=-1$ and $w_a=0$, while the CPL form approaches $w_0+w_a$ as $a\rightarrow0$.

Assuming that dark energy is separately conserved, its energy density obeys
\begin{equation}
    \dot{\rho}_{\rm de}
    +3H\left[1+w(a)\right]\rho_{\rm de}=0 .
    \label{eq:de_conservation}
\end{equation}
Substituting Eq.~(\ref{eq:CPL}) into Eq.~(\ref{eq:de_conservation}) gives
\begin{equation}
    \rho_{\rm de}(a)
    =
    \rho_{{\rm de},0}
    a^{-3(1+w_0+w_a)}
    \exp\left[-3w_a(1-a)\right],
    \label{eq:rho_de}
\end{equation}
where $\rho_{{\rm de},0}$ is the dark energy density at the present epoch.
The parameters $w_0$ and $w_a$ determine the evolution of the dark energy density and its contribution to cosmic expansion.

The evolution of dark energy perturbations requires additional information beyond the equation of state.
In a fluid description, an important quantity governing the clustering properties of dark energy is the rest-frame sound speed, defined by
\begin{equation}
    c_s^2
    =
    \left.
    \frac{\delta p_{\rm de}}
         {\delta\rho_{\rm de}}
    \right|_{\rm rest},
    \label{eq:cs2}
\end{equation}
where $\delta p_{\rm de}$ and $\delta\rho_{\rm de}$ denote the pressure and density perturbations of dark energy, respectively.
For $c_s^2=1$, dark energy perturbations are strongly suppressed on sub-horizon scales and dark energy remains effectively smooth on these scales.
We refer to this case as the smooth $w_0w_a$CDM model.
For sufficiently small values of $c_s^2$, dark energy perturbations can become non-negligible
on sub-horizon scales and affect the growth of cosmic structure.

\subsection{PPF description of dark energy perturbations}

The CPL parametrization allows the dark energy equation of state to cross the phantom divide, $w=-1$. 
In the conventional fluid treatment, a fixed rest-frame sound speed prescription becomes ill-defined
as the equation of state crosses $w=-1$
\citep{KunzSapone2006_phantomCrossing}. 
Simply setting dark energy perturbations to zero is not consistent with the conservation of energy and momentum for $w\neq-1$. 
The PPF framework relates the momentum densities of dark energy and matter on large scales
and requires dark energy to remain relatively smooth compared with matter on small scales.

To interpolate between these two limits, PPF introduces a dynamical variable $\Gamma$
\citep{Hu2008_PPF}. 
For a spatially flat universe, it is related to the rest-frame dark energy density perturbation by
\begin{equation}
    k^2\Gamma
    =
    -4\pi G a^2\delta\rho_{\rm de}^{\rm rest}.
    \label{eq:Gamma_def}
\end{equation} 
The evolution of $\Gamma$ is governed by
\begin{equation}
    \left(1+c_\Gamma^2k_H^2\right)
    \left[
        \Gamma'
        +\Gamma
        +c_\Gamma^2k_H^2\Gamma
    \right]
    =S,
    \label{eq:Gamma_evolution}
\end{equation}
where $k_H= k/(aH)$, a prime denotes a derivative with respect to $\ln a$,
and $S$ is determined by the large-scale relation between the momentum densities of dark energy and matter. 
The parameter $c_\Gamma$ sets the transition scale, with $c_\Gamma=0.4c_s$
\citep{FangHuLewis2008_PPF}. 
This prescription allows dark energy perturbations to be evolved across $w=-1$
without the singular behaviour associated with the conventional fluid treatment.

\section{Observational data and analysis}

We perform Bayesian parameter inference using Markov chain Monte Carlo (MCMC) sampling implemented in \textsc{cobaya}
\citep{TorradoLewis2021_cobaya,LewisBridle2002_MCMC,Lewis2013_MCMC,Neal2005_MCMC},   
with the theoretical cosmological predictions computed using \textsc{class}
\citep{BlasLesgourguesTram2011_class}. 
For clarity, we refer to the CPL model with $c_s^2=1$ as $w_0w_a$CDM, 
while models in which $c_s^2$ is not fixed to unity are referred to as clustering dark energy (CDE). 
The derived parameter
$S_8 = \sigma_8\sqrt{\Omega_{\rm m}/0.3}$
is used to characterize the amplitude of matter fluctuations.
The sampled parameters and their prior ranges are summarized in Table~\ref{tab:priors}. 
We also consider the limiting case $c_s^2=0$, for which the sound speed is fixed rather than sampled. 
The convergence of the MCMC chains is monitored using the Gelman--Rubin statistic, and we require $R-1<0.01$
\citep{GelmanRubin1992_convergence}.

\begin{table}
\centering
\caption{
Sampled parameters and uniform prior ranges adopted in the different analyses.
For the late-time analysis, $r_d=(H_0r_d)/H_0$ is treated as a derived parameter.
}
\label{tab:priors}

\begin{tabular}{ll}
\hline
Parameter & Uniform prior \\
\hline

\multicolumn{2}{@{}l@{}}{\bfseries All analyses} \\

$H_0\,[{\rm km\,s^{-1}\,Mpc^{-1}}]$
    & $[20,\,100]$ \\

\multicolumn{2}{@{}l@{}}{\bfseries CMB analyses} \\

$\ln(10^{10}A_s)$
    & $[1.61,\,3.91]$ \\

$n_s$
    & $[0.8,\,1.2]$ \\

$\omega_b$
    & $[0.005,\,0.1]$ \\

$\omega_{\rm cdm}$
    & $[0.001,\,0.99]$ \\

$\tau$
    & $[0.01,\,0.8]$ \\

\multicolumn{2}{@{}l@{}}{\bfseries Late-time analysis} \\

$H_0r_d\,[{\rm km\,s^{-1}}]$
    & $[1000,\,100000]$ \\

$\Omega_{\rm m}$
    & $[0.15,\,0.6]$ \\

$\sigma_8$
    & $[0.2,\,1.5]$ \\

\multicolumn{2}{@{}l@{}}{\bfseries\boldmath $w_0w_a$CDM and CDE models} \\

$w_0$
    & $[-3,\,1]$ \\

$w_a$
    & $[-3,\,2]$ \\

\multicolumn{2}{@{}l@{}}{\bfseries CDE: flat sound speed prior} \\

$c_s^2$
    & $[0,\,1]$ \\

\multicolumn{2}{@{}l@{}}{\bfseries CDE: logarithmic sound speed prior} \\

$\log_{10}c_s^2$
    & $[-8,\,0]$ \\

\hline
\end{tabular}

\end{table}

\subsection{Type Ia supernovae}

Type Ia supernovae (SNe Ia) can be used as standardizable candles to probe the luminosity distance--redshift relation
and constrain the late-time expansion history of the Universe. 
We use the Pantheon+ compilation, hereafter denoted PantheonPlus,
over the redshift range $0.01<z<2.26$
\citep{Brout2022_PantheonPlus,Scolnic2022_PantheonPlus}. 
As an alternative SN sample, we also use DES-Dovekie,
obtained from a reanalysis of the DES five-year supernova sample using an updated photometric cross-calibration
and a retrained SALT3 light-curve model
\citep{Popovic2026_DESDovekie}. 
PantheonPlus and DES-Dovekie are adopted as alternative SN samples in separate data combinations.

The SN measurements are expressed in terms of the distance modulus,
\begin{equation}
    \mu(z)
    =
    5\log_{10}
    \left[
        \frac{d_L(z)}{\mathrm{Mpc}}
    \right]
    +25,
    \label{eq:distance_modulus}
\end{equation}
where $d_L(z)$ is the luminosity distance. 
For the spatially flat cosmology considered here,
\begin{equation}
    d_L(z)
    =
    (1+z)c
    \int_0^z \frac{dz'}{H(z')}.
    \label{eq:luminosity_distance}
\end{equation} 
The SN likelihood is constructed using the full covariance matrix,
including both statistical and systematic uncertainties,
with the absolute magnitude marginalized over.

\subsection{Baryon acoustic oscillations}

BAO originate from acoustic waves in the photon--baryon plasma in the early Universe,
leaving a characteristic scale in the matter distribution that can be used as a standard ruler to probe the cosmic expansion. 
We use the DESI DR2 BAO measurements from the first three years of observations,
including galaxy and quasar tracers together with the Ly$\alpha$ forest over the redshift range $0.1<z<4.2$ 
\citep{Adame2025_DESI,DESI2025_DR2cosmology,AbdulKarim2025Lya_DESI,
Lodha2025_DESIextended,Elbers2025_DESI,Gu2025_DESIDDE}.

The characteristic BAO scale is set by the comoving sound horizon at the baryon-drag epoch,
\begin{equation}
    r_d
    =
    \int_{z_d}^{\infty}
    \frac{c_s(z)}{H(z)}
    \,dz,
    \label{eq:rd}
\end{equation} 
where $z_d$ denotes the drag redshift and $c_s(z)$ is the sound speed of the photon--baryon fluid,
which is distinct from the dark energy rest-frame sound speed squared $c_s^2$ considered in this work.  
For the spatially flat cosmology considered here, the transverse comoving distance is
\begin{equation}
    D_M(z)
    =
    c\int_0^z
    \frac{dz'}{H(z')},
    \label{eq:DM}
\end{equation}
while the Hubble distance is given by
\begin{equation}
    D_H(z)
    =
    \frac{c}{H(z)}.
    \label{eq:DH}
\end{equation} 
For isotropic BAO measurements, the volume-averaged distance is
\begin{equation}
    D_V(z)
    =
    \left[
        zD_H(z)D_M^2(z)
    \right]^{1/3}.
    \label{eq:DV}
\end{equation}

The DESI DR2 BAO measurements constrain the distance ratios $D_M/r_d$ and $D_H/r_d$ for the anisotropic measurements,
while the lowest-redshift isotropic measurement is expressed in terms of $D_V/r_d$. 
The DESI DR2 BAO likelihood is constructed from these measurements and their covariance matrix.

\subsection{Cosmic microwave background}

CMB temperature and polarization anisotropies provide constraints on cosmological parameters through their angular power spectra. 
We use the Planck 2018 low-$\ell$ TT and EE likelihoods,
together with the CamSpec high-$\ell$ TT, TE, and EE likelihood based on
the NPIPE maps from Planck Public Release 4 (PR4)
\citep{Planck2020_CMBLikelihood,Rosenberg2022_NPIPECamSpec}. 
In addition to the primary CMB anisotropies, we include CMB lensing information
using the joint ACT DR6 and Planck PR4 lensing likelihood
\citep{Qu2024_ACTDR6Lensing,Madhavacheril2024_ACTDR6Lensing,Carron2022_PlanckPR4Lensing}. 
These lensing measurements provide additional constraints on matter fluctuations
and the growth of cosmic structure.

\subsection{Cosmic chronometers}

The CC method infers the Hubble expansion rate $H(z)$
from differential age measurements of passively evolving galaxies at nearby redshifts
\citep{JimenezLoeb2002_CC}.
The Hubble parameter can be expressed as
\begin{equation}
    H(z)
    =
    -\frac{1}{1+z}
    \frac{\mathrm{d}z}{\mathrm{d}t},
    \label{eq:CC_Hz}
\end{equation}
We use a compilation of 34 CC measurements tabulated by \citet{Abedin2025_CC34}.
Among these measurements, 15 originate from
\citet{Moresco2012_CC,Moresco2015_CC,Moresco2016_CC};
for this subset, we use a covariance matrix constructed following the prescription of
\citet{Moresco2020_CCovariance}.
The remaining 19 measurements are treated as uncorrelated.

This treatment has also been adopted in recent analyses
\citep{Kavya2025_CC,Mishra2026_CC}.
The CC contribution to the total $\chi^2$ is written as
\begin{equation}
    \chi^2_{\rm CC}
    =
    \chi^2_{\rm uncorr}
    +
    \chi^2_{\rm corr},
    \label{eq:chi2_CC}
\end{equation}
where the contribution from the uncorrelated measurements is
\begin{equation}
    \chi^2_{\rm uncorr}
    =
    \sum_i
    \frac{
        \left[
            H_{\rm th}(z_i)-H_{\rm obs}(z_i)
        \right]^2
    }{
        \sigma_{H,i}^2
    },
    \label{eq:chi2_CC_uncorr}
\end{equation}
and the contribution from the correlated measurements is
\begin{equation}
    \chi^2_{\rm corr}
    =
    \Delta\mathbf{H}_{\rm corr}^{\rm T}
    \mathbf{C}_{\rm corr}^{-1}
    \Delta\mathbf{H}_{\rm corr},
    \label{eq:chi2_CC_corr}
\end{equation}
with
\begin{equation}
    \Delta\mathbf{H}_{\rm corr}
    =
    \mathbf{H}_{\rm th,corr}
    -
    \mathbf{H}_{\rm obs,corr}.
    \label{eq:CC_residual}
\end{equation}
Here, $\mathbf{C}_{\rm corr}$ is the covariance matrix of the 15 correlated measurements.

\subsection{Weyl potential measurements}

Gravitational lensing is sensitive to the Weyl potential,
\begin{equation}
    \Psi_{\rm W}
    =
    \frac{\Phi+\Psi}{2},
    \label{eq:weyl_potential}
\end{equation}
where $\Phi$ and $\Psi$ are the two scalar metric potentials.
The redshift evolution of the Weyl potential can be described by a function $\hat{J}(z)$,
referred to as the Weyl evolution,
which can be measured using galaxy clustering and galaxy--galaxy lensing
\citep{Tutusaus2023_Weyl}.
We use the measurements of $\hat{J}$ obtained from the first three years of the Dark Energy Survey (DES Y3) data.
Specifically, we adopt the measurements obtained without CMB priors and with the pessimistic scale cuts
at the four effective redshifts
$z=0.295$, $0.467$, $0.626$, and $0.771$. 
The more restrictive scale cuts are adopted to reduce the sensitivity to nonlinear modelling. 
The background evolution in the original analysis is assumed to follow $\Lambda$CDM. 
An advantage of this approach is that $\hat{J}$ is measured separately
in each redshift bin, without assuming a specific theory of gravity or
prescribing its redshift evolution, allowing the measurements to be
directly compared with theoretical predictions
\citep{Tutusaus2024_Weyl}.

For comparison with the cosmological models considered here, we adopt the GR relation
\begin{equation}
    \hat{J}_{\rm th}(z)
    =
    \Omega_{\rm m}(z)\sigma_8(z),
    \label{eq:Jhat_theory}
\end{equation}
as given in the GR limit of the Weyl evolution formalism
\citep{Grimm2024_EG},
where $\Omega_{\rm m}(z)$ is the matter density parameter and $\sigma_8(z)$ is the amplitude of matter fluctuations at redshift $z$.
We construct the likelihood using the measured $\hat{J}$ values and their covariance matrix,
\begin{equation}
    \chi^2_{\rm Weyl}
    =
    \Delta\hat{\mathbf{J}}^{\,\rm T}
    \mathbf{C}_{\rm Weyl}^{-1}
    \Delta\hat{\mathbf{J}},
    \label{eq:chi2_weyl}
\end{equation}
where
\begin{equation}
    \Delta\hat{\mathbf{J}}
    =
    \hat{\mathbf{J}}_{\rm obs}
    -
    \hat{\mathbf{J}}_{\rm th},
    \label{eq:weyl_residual}
\end{equation}
and $\mathbf{C}_{\rm Weyl}$ is the covariance matrix of the measured $\hat{J}$ values.

\subsection{Statistical analysis}

For each observational combination, the total $\chi^2$ is constructed from the contributions of the included data sets,
\begin{equation}
    \chi^2_{\rm tot}
    =
    \sum_i \chi_i^2 ,
    \label{eq:chi2_total}
\end{equation}
with the individual contributions determined by the data sets included in each combination. 
The likelihood is given by
\begin{equation}
    \mathcal{L}(\boldsymbol{\theta})
    \propto
    \exp\left[
        -\frac{\chi^2_{\rm tot}(\boldsymbol{\theta})}{2}
    \right],
    \label{eq:likelihood}
\end{equation}
where $\boldsymbol{\theta}$ denotes the model parameters. 
The posterior distribution is obtained from
\begin{equation}
    P(\boldsymbol{\theta}\mid\mathcal{D})
    \propto
    \mathcal{L}(\boldsymbol{\theta})
    \pi(\boldsymbol{\theta}),
    \label{eq:posterior}
\end{equation}
where $\pi(\boldsymbol{\theta})$ is the prior distribution.

\subsection{Information criteria for model comparison}

To compare the relative performance of the cosmological models considered in this work,
we use the Akaike Information Criterion (AIC) and the Deviance Information Criterion (DIC)
\citep{Akaike1974_AIC,Spiegelhalter2002_DIC,Liddle2007_DIC}.

The AIC is defined as
\begin{equation}
    {\rm AIC}
    =
    \chi^2_{\rm min}
    +
    2k,
    \label{eq:AIC}
\end{equation}
where $\chi^2_{\rm min}$ is the minimum value of the total $\chi^2$
and $k$ is the number of free parameters.

The DIC is defined as
\begin{equation}
    {\rm DIC}
    =
    D(\bar{\boldsymbol{\theta}})
    +
    2p_D
    =
    \overline{D(\boldsymbol{\theta})}
    +
    p_D,
    \label{eq:DIC}
\end{equation}
where $D(\boldsymbol{\theta})=-2\ln\mathcal{L}(\boldsymbol{\theta})$ is the deviance,
$\bar{\boldsymbol{\theta}}$ is the posterior-mean parameter vector,
and $\overline{D(\boldsymbol{\theta})}$ denotes the posterior mean of the deviance. 
The Bayesian complexity is given by
\begin{equation}
    p_D
    =
    \overline{\chi^2_{\rm tot}(\boldsymbol{\theta})}
    -
    \chi^2_{\rm tot}(\bar{\boldsymbol{\theta}}).
    \label{eq:pD}
\end{equation}

Lower values of AIC and DIC are preferred, as both criteria account for goodness of fit while penalizing model complexity.
We compare models using differences in AIC and DIC evaluated for the same observational data combination.

\subsection{Results and discussion}


\begin{figure*}
\centering
\includegraphics[width=1.0\textwidth]{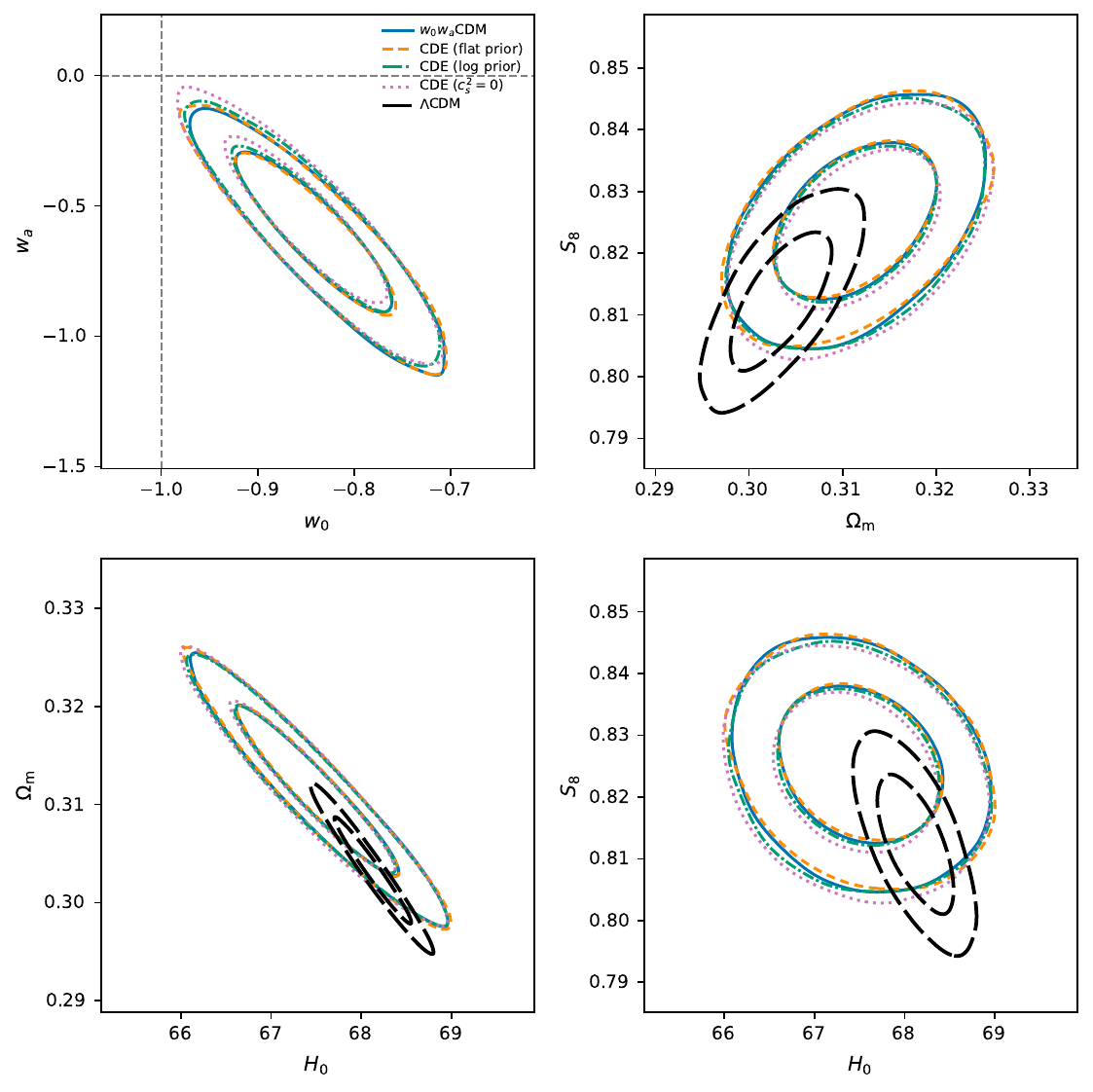}
\caption{
Constraints from the full data combination
(CMB + PantheonPlus + DESI DR2 BAO + Weyl)
for $\Lambda$CDM, $w_0w_a$CDM,
CDE with flat and logarithmic sound speed priors,
and CDE with $c_s^2=0$.
The panels show the $w_0$--$w_a$,
$\Omega_{\rm m}$--$S_8$,
$H_0$--$\Omega_{\rm m}$,
and $H_0$--$S_8$ constraints.
The contours correspond to 68 and 95 per cent credible regions.
The grey dashed lines in the $w_0$--$w_a$ panel mark the
$\Lambda$CDM limit, $w_0=-1$ and $w_a=0$.
}
\label{fig:full_model_constraints}
\end{figure*}


\begin{figure*}
\centering
\includegraphics[width=1.0\textwidth]{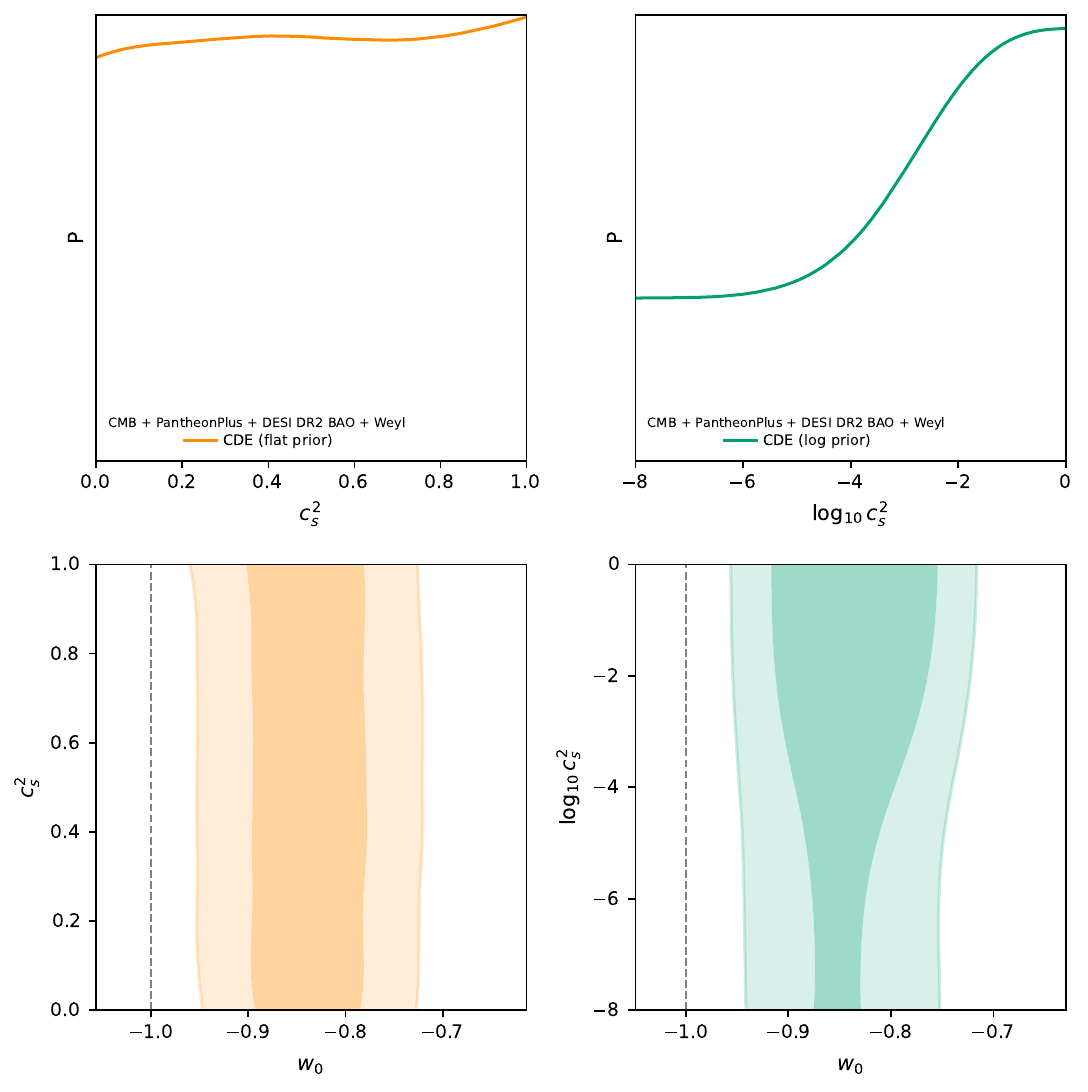}
\caption{
Constraints on the dark energy rest-frame sound speed from the full data combination.
The upper panels show the normalized posterior densities
of $c_s^2$ and $\log_{10}c_s^2$
for the flat prior $c_s^2\in[0,1]$
and the logarithmic prior $\log_{10}c_s^2\in[-8,0]$, respectively.
Here, $P$ denotes the normalized posterior density.
The lower panels show the corresponding
$w_0$--$c_s^2$ and $w_0$--$\log_{10}c_s^2$ constraints,
with the shaded regions corresponding to 68 and 95 per cent credible regions.
The vertical grey dashed lines mark $w_0=-1$.
}

\label{fig:sound_speed_constraints}
\end{figure*}


\begin{figure*}
\centering
\includegraphics[width=1.0\textwidth]{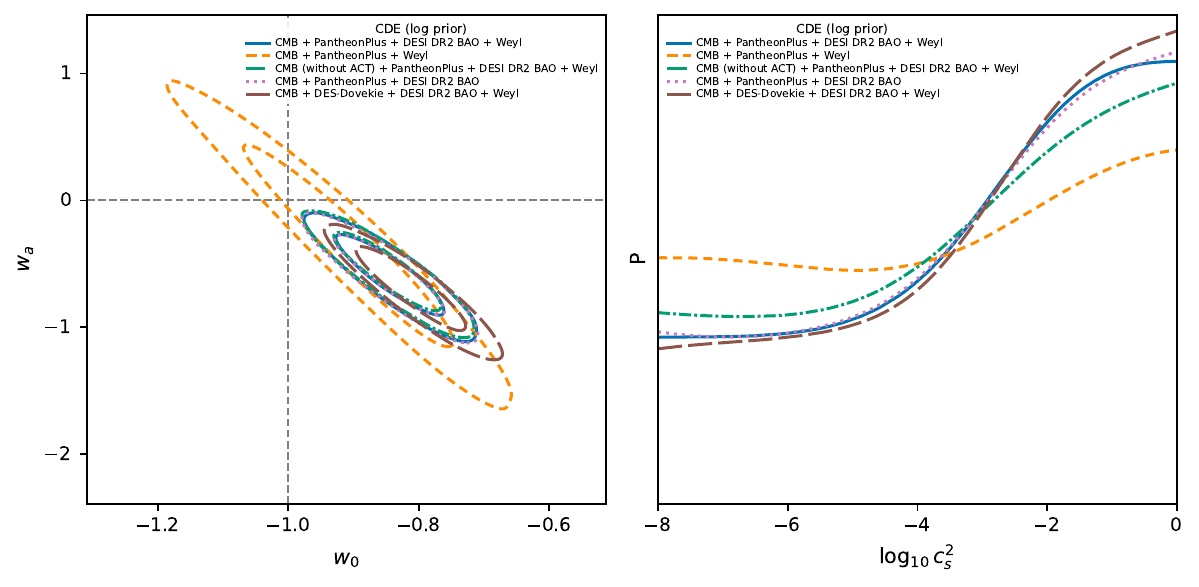} 
\caption{
CDE constraints with the logarithmic sound speed prior 
for different data combinations. 
The left panel shows the 68 and 95 per cent credible regions 
in the $w_0$--$w_a$ plane,
while the right panel shows the normalized posterior density 
of $\log_{10}c_s^2$. 
Here, CMB denotes the full CMB combination,
while CMB (without ACT) uses Planck PR4 lensing-only
instead of the joint ACT DR6 and Planck PR4 CMB lensing likelihood. 
The full combination
(CMB + PantheonPlus + DESI DR2 BAO + Weyl)
is compared with combinations without DESI DR2 BAO,
without ACT, without Weyl,
and with PantheonPlus replaced by DES-Dovekie. 
The grey dashed lines mark the $\Lambda$CDM limit,
$w_0=-1$ and $w_a=0$.
}
\label{fig:robustness_constraints}
\end{figure*}


\begin{figure*}
\centering
\includegraphics[width=1.0\textwidth]{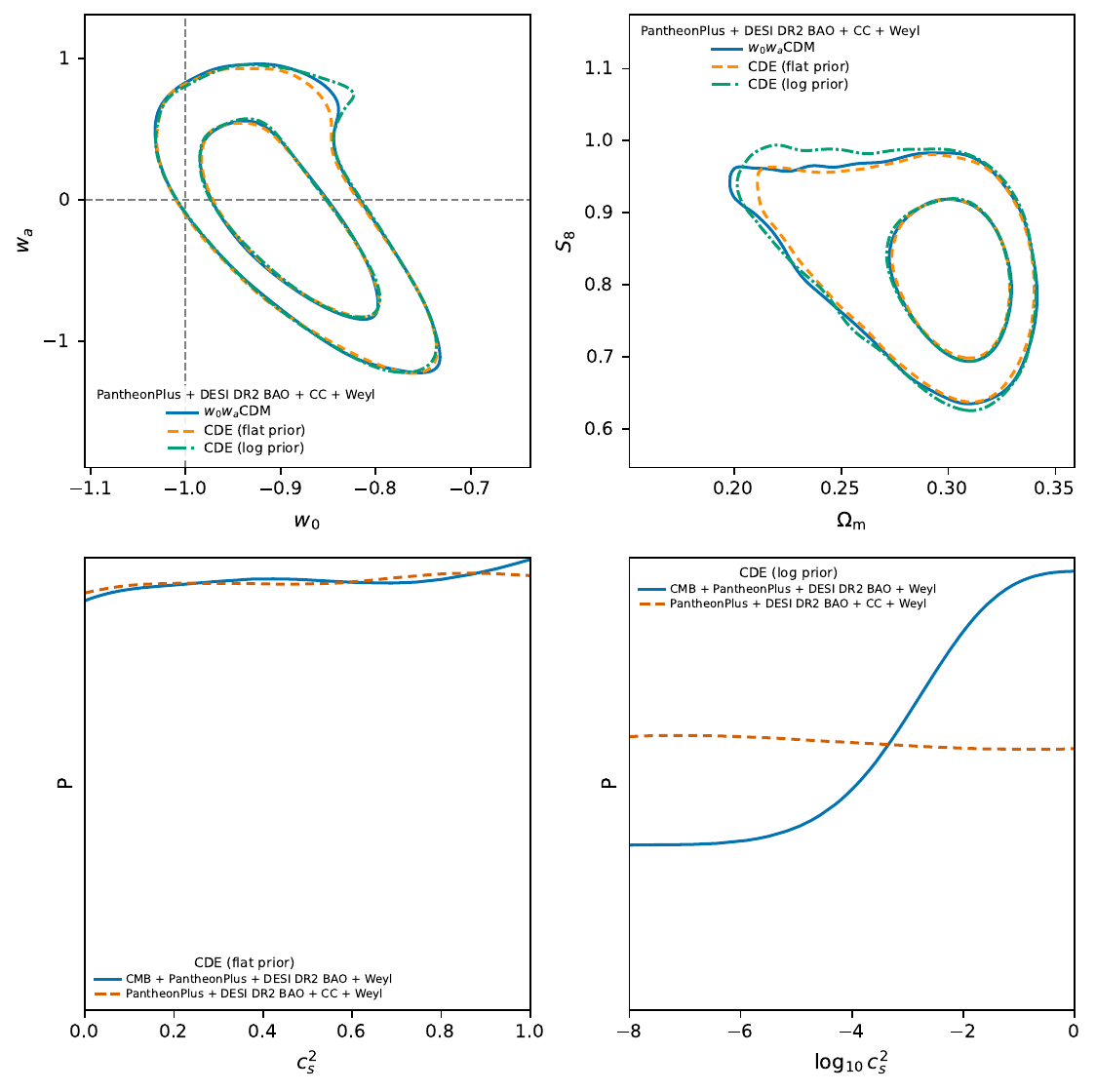}
\caption{
Constraints from the late-time data combination
(PantheonPlus + DESI DR2 BAO + CC + Weyl)
and comparison with the corresponding full-data sound speed posteriors.
The upper panels show the 68 and 95 per cent credible regions
in the $w_0$--$w_a$ and $\Omega_{\rm m}$--$S_8$ planes
for $w_0w_a$CDM and CDE with flat and logarithmic sound speed priors. 
The lower panels compare the $c_s^2$ and $\log_{10}c_s^2$ posteriors
obtained from the full and late-time data combinations
for the flat and logarithmic priors, respectively. 
The grey dashed lines mark the $\Lambda$CDM limit,
$w_0=-1$ and $w_a=0$.
}
\label{fig:late_time_constraints}
\end{figure*}


\begin{table*}
\caption{
Constraints from the full data combination
(CMB + PantheonPlus + DESI DR2 BAO + Weyl).
Quoted values are posterior means with
68 per cent credible intervals.
}
\label{tab:full_constraints}
\centering
\small
\setlength{\tabcolsep}{5.0pt}
\adjustbox{max width=\linewidth}{
\begin{tabular}{@{}lcccccc@{}}
\toprule
Model
&
$H_0\,[\mathrm{km\,s^{-1}\,Mpc^{-1}}]$
&
$\Omega_{\rm m}$
&
$S_8$
&
$w_0$
&
$w_a$
&
Sound speed
\\
\midrule

$\Lambda$CDM
&
$68.12\pm0.28$
&
$0.3034\pm0.0036$
&
$0.8126^{+0.0073}_{-0.0072}$
&
--
&
--
&
--
\\

$w_0w_a$CDM
&
$67.51\pm0.59$
&
$0.3114\pm0.0057$
&
$0.8252^{+0.0084}_{-0.0085}$
&
$-0.838\pm0.054$
&
$-0.612\pm0.205$
&
$c_s^2=1$ (fixed)
\\

CDE (flat prior)
&
$67.51\pm0.59$
&
$0.3114^{+0.0057}_{-0.0058}$
&
$0.8255\pm0.0083$
&
$-0.838\pm0.055$
&
$-0.614^{+0.206}_{-0.205}$
&
$c_s^2=0.504\pm0.341$
\\

CDE (log prior)
&
$67.48\pm0.59$
&
$0.3115\pm0.0056$
&
$0.8247\pm0.0084$
&
$-0.841\pm0.054$
&
$-0.593^{+0.208}_{-0.207}$
&
$\log_{10}c_s^2=-3.142^{+2.337}_{-2.820}$
\\

CDE ($c_s^2=0$)
&
$67.46^{+0.59}_{-0.60}$
&
$0.3117^{+0.0058}_{-0.0057}$
&
$0.8239\pm0.0085$
&
$-0.847\pm0.055$
&
$-0.565^{+0.212}_{-0.211}$
&
$c_s^2=0$ (fixed)
\\

\bottomrule
\end{tabular}
}
\end{table*}


\begin{table*}
\caption{
CDE constraints with the logarithmic sound speed prior
for different data combinations.
Quoted values are posterior means with
68 per cent credible intervals.
}
\label{tab:robustness}
\centering
\scriptsize
\setlength{\tabcolsep}{2.5pt}
\adjustbox{max width=\linewidth}{
\begin{tabular}{@{}p{59mm}cccccc@{}}
\toprule
Observational data combination
&
$w_0$
&
$w_a$
&
$H_0\,[\mathrm{km\,s^{-1}\,Mpc^{-1}}]$
&
$\Omega_{\rm m}$
&
$S_8$
&
$\log_{10}c_s^2$
\\
\midrule

CMB
+ PantheonPlus
+ DESI DR2 BAO
+ Weyl
&
$-0.841\pm0.054$
&
$-0.593^{+0.208}_{-0.207}$
&
$67.48\pm0.59$
&
$0.3115\pm0.0056$
&
$0.8247\pm0.0084$
&
$-3.142^{+2.337}_{-2.820}$
\\[2pt]

CMB
+ PantheonPlus
+ Weyl
&
$-0.903^{+0.105}_{-0.106}$
&
$-0.376^{+0.530}_{-0.524}$
&
$67.09^{+1.32}_{-1.34}$
&
$0.3172^{+0.0133}_{-0.0132}$
&
$0.8316\pm0.0105$
&
$-3.704^{+2.688}_{-2.891}$
\\[2pt]

CMB (without ACT)
+ PantheonPlus
+ DESI DR2 BAO
+ Weyl
&
$-0.845\pm0.054$
&
$-0.567^{+0.205}_{-0.204}$
&
$67.45^{+0.58}_{-0.59}$
&
$0.3115\pm0.0056$
&
$0.8215^{+0.0087}_{-0.0088}$
&
$-3.319^{+2.462}_{-2.865}$
\\[2pt]

CMB
+ PantheonPlus
+ DESI DR2 BAO
&
$-0.842\pm0.055$
&
$-0.594^{+0.209}_{-0.208}$
&
$67.50^{+0.59}_{-0.58}$
&
$0.3115\pm0.0056$
&
$0.8254\pm0.0084$
&
$-3.152^{+2.364}_{-2.805}$
\\[2pt]

CMB
+ DES-Dovekie
+ DESI DR2 BAO
+ Weyl
&
$-0.809^{+0.055}_{-0.056}$
&
$-0.707^{+0.221}_{-0.219}$
&
$67.29\pm0.54$
&
$0.3136\pm0.0054$
&
$0.8270\pm0.0086$
&
$-3.069^{+2.312}_{-2.796}$
\\

\bottomrule
\end{tabular}
}
\end{table*}


\begin{table*}
\caption{
Constraints from the late-time data combination
(PantheonPlus + DESI DR2 BAO + CC + Weyl).
Quoted values are posterior means with
68 per cent credible intervals.
}
\label{tab:late_constraints}
\centering
\scriptsize
\setlength{\tabcolsep}{3.2pt}
\adjustbox{max width=\linewidth}{
\begin{tabular}{@{}lcccccccc@{}}
\toprule
Model
&
$H_0$
&
$H_0r_d$
&
$r_d$
&
$\Omega_{\rm m}$
&
$S_8$
&
$w_0$
&
$w_a$
&
Sound speed
\\
&
$[\mathrm{km\,s^{-1}\,Mpc^{-1}}]$
&
$[\mathrm{km\,s^{-1}}]$
&
$[\mathrm{Mpc}]$
&
&
&
&
&
\\
\midrule

$w_0w_a$CDM
&
$68.99^{+2.35}_{-2.37}$
&
$9973.5^{+88.2}_{-88.3}$
&
$144.74^{+4.88}_{-4.82}$
&
$0.2953^{+0.0220}_{-0.0205}$
&
$0.8186^{+0.0689}_{-0.0710}$
&
$-0.892^{+0.058}_{-0.057}$
&
$-0.107^{+0.495}_{-0.460}$
&
$c_s^2=1$ (fixed)
\\

CDE (flat prior)
&
$68.86^{+2.32}_{-2.33}$
&
$9973.7^{+87.4}_{-87.7}$
&
$145.00^{+4.78}_{-4.83}$
&
$0.2963^{+0.0208}_{-0.0194}$
&
$0.8185^{+0.0688}_{-0.0689}$
&
$-0.892^{+0.058}_{-0.057}$
&
$-0.114^{+0.476}_{-0.460}$
&
$c_s^2=0.503^{+0.338}_{-0.341}$
\\

CDE (log prior)
&
$68.93^{+2.31}_{-2.30}$
&
$9972.4^{+86.9}_{-86.8}$
&
$144.82^{+4.67}_{-4.69}$
&
$0.2944^{+0.0226}_{-0.0203}$
&
$0.8219^{+0.0710}_{-0.0730}$
&
$-0.891\pm0.058$
&
$-0.096^{+0.493}_{-0.471}$
&
$\log_{10}c_s^2=-4.043^{+2.728}_{-2.714}$
\\

\bottomrule
\end{tabular}
}
\end{table*}


\begin{table*}
\caption{
Model comparison statistics for the six data combinations considered.
Relative quantities are computed with respect to $\Lambda$CDM
when it is included in the corresponding combination,
and otherwise with respect to $w_0w_a$CDM.
All differences are evaluated only between models fitted to the same
data combination.
}
\label{tab:model_comparison}
\centering
\scriptsize
\setlength{\tabcolsep}{2.5pt}

\begin{tabularx}{\textwidth}
{@{}l*{6}{>{\centering\arraybackslash}X}@{}}
\toprule
Model
&
$\chi^2_{\min}$
&
$\Delta\chi^2$
&
AIC
&
$\Delta$AIC
&
DIC
&
$\Delta$DIC
\\
\midrule

\multicolumn{7}{@{}l@{}}{%
\parbox{\textwidth}{%
\bfseries
CMB + PantheonPlus + DESI DR2 BAO + Weyl
}
}
\\

$\Lambda$CDM
& $12406.48$
& $0.00$
& $12436.48$
& $0.00$
& $12434.13$
& $0.00$
\\

$w_0w_a$CDM
& $12399.06$
& $-7.42$
& $12433.06$
& $-3.42$
& $12428.79$
& $-5.34$
\\

CDE (flat prior)
& $12398.65$
& $-7.82$
& $12434.65$
& $-1.82$
& $12428.39$
& $-5.75$
\\

CDE (log prior)
& $12398.52$
& $-7.96$
& $12434.52$
& $-1.96$
& $12429.06$
& $-5.08$
\\

CDE ($c_s^2=0$)
& $12400.51$
& $-5.97$
& $12434.51$
& $-1.97$
& $12430.33$
& $-3.80$
\\

\addlinespace[4pt]

\multicolumn{7}{@{}l@{}}{%
\parbox{\textwidth}{%
\bfseries
CMB + PantheonPlus + Weyl
}
}
\\

$\Lambda$CDM
& $12389.86$
& $0.00$
& $12419.86$
& $0.00$
& $12415.82$
& $0.00$
\\

$w_0w_a$CDM
& $12388.11$
& $-1.75$
& $12422.11$
& $2.25$
& $12415.82$
& $0.01$
\\

CDE (log prior)
& $12388.71$
& $-1.16$
& $12424.71$
& $4.84$
& $12411.14$
& $-4.68$
\\

\addlinespace[4pt]

\multicolumn{7}{@{}l@{}}{%
\parbox{\textwidth}{%
\bfseries
CMB (without ACT) + PantheonPlus + DESI DR2 BAO + Weyl
}
}
\\

$w_0w_a$CDM
& $12387.39$
& $0.00$
& $12421.39$
& $0.00$
& $12416.65$
& $0.00$
\\

CDE (log prior)
& $12387.64$
& $0.25$
& $12423.64$
& $2.25$
& $12416.99$
& $0.34$
\\

\addlinespace[4pt]

\multicolumn{7}{@{}l@{}}{%
\parbox{\textwidth}{%
\bfseries
CMB + PantheonPlus + DESI DR2 BAO
}
}
\\

$w_0w_a$CDM
& $12396.16$
& $0.00$
& $12430.16$
& $0.00$
& $12426.08$
& $0.00$
\\

CDE (log prior)
& $12396.58$
& $0.42$
& $12432.58$
& $2.42$
& $12426.81$
& $0.73$
\\

\addlinespace[4pt]

\multicolumn{7}{@{}l@{}}{%
\parbox{\textwidth}{%
\bfseries
CMB + DES-Dovekie + DESI DR2 BAO + Weyl
}
}
\\

$w_0w_a$CDM
& $12624.98$
& $0.00$
& $12658.98$
& $0.00$
& $12654.92$
& $0.00$
\\

CDE (log prior)
& $12625.24$
& $0.26$
& $12661.24$
& $2.26$
& $12655.26$
& $0.34$
\\

\addlinespace[4pt]

\multicolumn{7}{@{}l@{}}{%
\parbox{\textwidth}{%
\bfseries
PantheonPlus + DESI DR2 BAO + CC + Weyl
}
}
\\

$w_0w_a$CDM
& $1428.47$
& $0.00$
& $1440.47$
& $0.00$
& $1439.23$
& $0.00$
\\

CDE (flat prior)
& $1428.45$
& $-0.02$
& $1442.45$
& $1.98$
& $1439.38$
& $0.15$
\\

CDE (log prior)
& $1428.45$
& $-0.02$
& $1442.45$
& $1.98$
& $1438.84$
& $-0.39$
\\

\bottomrule
\end{tabularx}
\end{table*}


\begin{table*}
\caption{
Best-fit $\chi^2$ contributions for the six data combinations considered.
The Lensing column gives the $\chi^2$ contribution from the joint
ACT DR6 and Planck PR4 CMB lensing likelihood,
except for CMB (without ACT), for which the Planck PR4
lensing-only likelihood is used.
}
\label{tab:chi2_breakdown}
\centering
\scriptsize
\setlength{\tabcolsep}{1.8pt}

\begin{tabularx}{\textwidth}
{@{}l*{9}{>{\centering\arraybackslash}X}@{}}
\toprule
Model
&
low-$\ell$ TT
&
low-$\ell$ EE
&
CamSpec
&
Lensing
&
SNe
&
BAO
&
Weyl
&
CC
&
Total
\\
\midrule

\multicolumn{10}{@{}l@{}}{%
\parbox{\textwidth}{%
\bfseries
CMB + PantheonPlus + DESI DR2 BAO + Weyl
}}
\\

$\Lambda$CDM
& $22.49$
& $395.76$
& $10546.86$
& $19.68$
& $1405.21$
& $13.83$
& $2.66$
& --
& $12406.48$
\\

$w_0w_a$CDM
& $23.17$
& $396.19$
& $10544.86$
& $19.57$
& $1402.84$
& $9.86$
& $2.58$
& --
& $12399.06$
\\

CDE (flat prior)
& $23.35$
& $395.71$
& $10543.22$
& $19.56$
& $1403.38$
& $10.85$
& $2.59$
& --
& $12398.65$
\\

CDE (log prior)
& $23.12$
& $395.69$
& $10544.93$
& $19.69$
& $1403.06$
& $9.52$
& $2.50$
& --
& $12398.52$
\\

CDE ($c_s^2=0$)
& $23.80$
& $396.56$
& $10543.45$
& $20.61$
& $1404.10$
& $9.51$
& $2.48$
& --
& $12400.51$
\\

\addlinespace[4pt]

\multicolumn{10}{@{}l@{}}{%
\parbox{\textwidth}{%
\bfseries
CMB + PantheonPlus + Weyl
}}
\\

$\Lambda$CDM
& $23.54$
& $396.06$
& $10543.88$
& $19.72$
& $1403.49$
& --
& $3.17$
& --
& $12389.86$
\\

$w_0w_a$CDM
& $23.08$
& $395.70$
& $10543.75$
& $19.68$
& $1403.35$
& --
& $2.55$
& --
& $12388.11$
\\

CDE (log prior)
& $22.95$
& $395.71$
& $10544.36$
& $19.50$
& $1403.58$
& --
& $2.60$
& --
& $12388.71$
\\

\addlinespace[4pt]

\multicolumn{10}{@{}l@{}}{%
\parbox{\textwidth}{%
\bfseries
CMB (without ACT) + PantheonPlus + DESI DR2 BAO + Weyl
}}
\\

$w_0w_a$CDM
& $22.78$
& $396.20$
& $10545.17$
& $8.30$
& $1403.13$
& $9.29$
& $2.52$
& --
& $12387.39$
\\

CDE (log prior)
& $22.83$
& $395.68$
& $10544.88$
& $8.90$
& $1403.48$
& $9.43$
& $2.45$
& --
& $12387.64$
\\

\addlinespace[4pt]

\multicolumn{10}{@{}l@{}}{%
\parbox{\textwidth}{%
\bfseries
CMB + PantheonPlus + DESI DR2 BAO
}}
\\

$w_0w_a$CDM
& $22.95$
& $395.84$
& $10544.18$
& $20.05$
& $1403.09$
& $10.04$
& --
& --
& $12396.16$
\\

CDE (log prior)
& $22.33$
& $395.71$
& $10545.86$
& $19.90$
& $1403.25$
& $9.52$
& --
& --
& $12396.58$
\\

\addlinespace[4pt]

\multicolumn{10}{@{}l@{}}{%
\parbox{\textwidth}{%
\bfseries
CMB + DES-Dovekie + DESI DR2 BAO + Weyl
}}
\\

$w_0w_a$CDM
& $22.84$
& $396.12$
& $10545.11$
& $19.59$
& $1629.58$
& $9.29$
& $2.45$
& --
& $12624.98$
\\

CDE (log prior)
& $22.70$
& $396.02$
& $10545.69$
& $19.54$
& $1629.80$
& $9.02$
& $2.46$
& --
& $12625.24$
\\

\addlinespace[4pt]

\multicolumn{10}{@{}l@{}}{%
\parbox{\textwidth}{%
\bfseries
PantheonPlus + DESI DR2 BAO + CC + Weyl
}}
\\

$w_0w_a$CDM
& --
& --
& --
& --
& $1402.51$
& $8.88$
& $2.45$
& $14.63$
& $1428.47$
\\

CDE (flat prior)
& --
& --
& --
& --
& $1402.52$
& $8.86$
& $2.41$
& $14.66$
& $1428.45$
\\

CDE (log prior)
& --
& --
& --
& --
& $1402.59$
& $8.74$
& $2.47$
& $14.66$
& $1428.45$
\\

\bottomrule
\end{tabularx}
\end{table*}

Figure~\ref{fig:full_model_constraints} and Table~\ref{tab:full_constraints}
present the main parameter constraints obtained from the full observational
data combination.
For the $w_0w_a$CDM model, we find
$w_0=-0.838\pm0.054$ and $w_a=-0.612\pm0.205$, with the allowed region
lying predominantly toward $w_0>-1$ and $w_a<0$.
The $\Lambda$CDM point, $w_0=-1$ and $w_a=0$, lies outside the
95 per cent credible region of the full-data $w_0$--$w_a$ constraints.
This corresponds to an evolution in which the dark energy equation of state
is phantom-like at earlier times and evolves toward $w>-1$ at late times.
The constraints obtained for CDE with a flat prior, a logarithmic prior,
and fixed $c_s^2=0$ are all very similar, and the corresponding
$w_0$--$w_a$ contours in Fig.~\ref{fig:full_model_constraints}
nearly overlap.
Relative to $\Lambda$CDM, allowing the CPL equation of state to evolve
leads to a slightly lower $H_0$ and slightly higher
$\Omega_{\rm m}$ and $S_8$.
Across the different CDE sound speed treatments, these parameters change
only slightly, with $S_8$ remaining around $0.824$--$0.826$ even in the
maximally clustering limit $c_s^2=0$.
At the current observational precision, allowing clustering freedom does
not appreciably raise $H_0$ or lower $S_8$.

Figure~\ref{fig:sound_speed_constraints} further illustrates the constraints
on the dark energy sound speed and the impact of the prior choice.
For a uniform prior $c_s^2\in[0,1]$, the full data give
$c_s^2=0.504\pm0.341$.
The corresponding one-dimensional posterior remains nearly flat over most
of the prior range, while the joint $w_0$--$c_s^2$ posterior remains broad
along the $c_s^2$ direction, indicating that $c_s^2$ is only weakly
constrained in this case.
When instead adopting a uniform prior
$\log_{10}c_s^2\in[-8,0]$, we obtain
$\log_{10}c_s^2=-3.142^{+2.337}_{-2.820}$.
As shown in Fig.~\ref{fig:sound_speed_constraints}, the posterior of
$\log_{10}c_s^2$ is broad and non-Gaussian, with the posterior density
generally increasing toward larger values and reaching its highest values
near the upper prior boundary.
The distribution does not exhibit a clearly localized interior peak,
while showing a tendency toward larger $c_s^2$, corresponding to a
smoother dark energy component.
A substantial range of small $c_s^2$ values remains allowed over several
orders of magnitude, so the quoted posterior mean and credible interval
summarize a broad distribution with only weak localization of a
characteristic sound speed scale.
The difference between the results obtained with the flat and logarithmic
priors further shows that the current inference of the dark energy sound
speed, and hence of its clustering properties, remains sensitive to the
adopted prior measure.

Figure~\ref{fig:robustness_constraints} and Table~\ref{tab:robustness}
examine the robustness of these results with respect to the choice of
observational data.
The most pronounced change occurs when DESI DR2 BAO is removed.
For the data combination without DESI DR2 BAO, we obtain
$w_0=-0.903^{+0.105}_{-0.106}$ and
$w_a=-0.376^{+0.530}_{-0.524}$, with substantially enlarged uncertainties
and a $w_0$--$w_a$ posterior extending much further toward the
$\Lambda$CDM region.
The constraints on $H_0$ and $\Omega_{\rm m}$ also broaden, with modest
shifts toward larger $\Omega_{\rm m}$ and $S_8$.
The posterior of $\log_{10}c_s^2$ broadens substantially as well, and its
tendency toward larger sound speeds becomes weaker. 
These changes show that DESI DR2 BAO plays an important role in tightening
the $w_0$--$w_a$ constraints and, through correlations with the
parameters governing the expansion history, also affects the sound speed
constraints. 
By comparison, replacing the joint ACT DR6 and Planck PR4 CMB lensing
likelihood with Planck PR4 lensing-only produces only limited changes in
the background parameters and in the sound speed posterior, with a modest
decrease in $S_8$.
Removing the Weyl potential measurements leads to results that are even
closer to those of the full combination.
The tendency toward larger sound speeds remains largely unchanged when
either ACT is excluded from the CMB lensing combination or the Weyl
measurements are removed.
Replacing PantheonPlus with DES-Dovekie leaves the overall
$w_0$--$w_a$ degeneracy direction similar but shifts the posterior toward
higher $w_0$ and more negative $w_a$, while leaving the overall shape of
the sound speed posterior similar.

Figure~\ref{fig:late_time_constraints} and Table~\ref{tab:late_constraints}
show the results obtained using the late-time data combination.
For $w_0w_a$CDM, the late-time data give
$w_0=-0.892^{+0.058}_{-0.057}$ and
$w_a=-0.107^{+0.495}_{-0.460}$.
Compared with the full data combination, the uncertainty on $w_a$ increases
substantially and the allowed region extends much further toward
$\Lambda$CDM, while the $w_0$--$w_a$ constraints remain highly consistent
among the different sound speed treatments.
The late-time data give
$H_0\simeq68.9~{\rm km\,s^{-1}\,Mpc^{-1}}$ and
$r_d\simeq145~{\rm Mpc}$, with only minor differences among the dynamical
dark energy models, whereas the constraints on $\Omega_{\rm m}$ and $S_8$
become considerably broader.
For the sound speed, the analysis with the flat prior gives
$c_s^2=0.503^{+0.338}_{-0.341}$, while the analysis with the logarithmic
prior gives
$\log_{10}c_s^2=-4.043^{+2.728}_{-2.714}$.
In both cases, the posterior retains much of the overall character of the
corresponding prior.
The tendency toward larger $c_s^2$ seen in the full data with the
logarithmic prior is substantially weakened in the late-time analysis,
indicating that the late-time data alone have limited power to distinguish
between different dark energy sound speeds and hence different clustering
strengths.

Table~\ref{tab:model_comparison} presents complementary statistics for model
comparison.
For the full data combination, extending $\Lambda$CDM to $w_0w_a$CDM gives
$\Delta\chi^2=-7.42$, $\Delta{\rm AIC}=-3.42$, and
$\Delta{\rm DIC}=-5.34$, indicating that allowing an evolving CPL equation
of state improves the overall fit and retains some statistical advantage
after accounting for the additional parameters.
Introducing the sound speed freedom leads to much smaller changes.
Relative to $w_0w_a$CDM, the CDE models with the flat and logarithmic
priors improve $\chi^2$ by only about $0.4$ and $0.5$, respectively,
while increasing the AIC by about $1.6$ and $1.5$.
The DIC values likewise show no consistent improvement when dark energy
clustering is introduced, while the fixed $c_s^2=0$ case is also not
favoured over $w_0w_a$CDM.
A similar pattern is found when the joint ACT DR6 and Planck PR4 CMB lensing
likelihood is replaced by Planck PR4 lensing-only, when the Weyl potential
measurements are removed, when PantheonPlus is replaced by DES-Dovekie,
and for the late-time combination.
When DESI DR2 BAO is removed, the preference for evolving CPL dynamics
is substantially reduced in the model comparison, with $w_0w_a$CDM giving
$\Delta{\rm AIC}=2.25$ and $\Delta{\rm DIC}=0.01$ relative to $\Lambda$CDM.
The data combination without DESI DR2 BAO is also exceptional in that
AIC and DIC give different rankings for the CDE model with the logarithmic
sound speed prior.
Relative to $\Lambda$CDM, the CDE model gives
$\Delta{\rm AIC}=4.84$ but $\Delta{\rm DIC}=-4.68$. 
Inspection of the DIC components shows that this behaviour is associated
with a marked reduction in the Bayesian complexity,
$p_D\simeq7.8$, compared with $p_D\simeq13.2$ for both
$\Lambda$CDM and $w_0w_a$CDM.
Since $p_D$ depends on the deviance evaluated at the posterior-mean point,
this reduction may reflect the sensitivity of the DIC complexity estimate
to the non-Gaussian structure of the joint posterior obtained when
DESI DR2 BAO is removed
\citep{Spiegelhalter2002_DIC,Liddle2007_DIC}. 
These results indicate that the statistical improvement found for the full
data combination is associated mainly with the evolving CPL background,
while introducing the sound speed as an additional degree of freedom
produces only small changes in the goodness of fit.

Table~\ref{tab:chi2_breakdown} further clarifies the origin of the changes
in the goodness of fit.
For the full data combination, the improvement of $w_0w_a$CDM relative to
$\Lambda$CDM is mainly associated with the DESI DR2 BAO and PantheonPlus
likelihoods, together with a smaller contribution from the CamSpec
likelihood, while the changes in the low-$\ell$ CMB, CMB lensing, and
Weyl potential likelihoods are comparatively modest.
Allowing the sound speed to vary produces only small changes in the individual
likelihood contributions, with no consistent improvement in the CMB lensing
or Weyl potential terms.
Current observations nevertheless show some sensitivity to the
perturbative properties of dynamical dark energy, although this sensitivity
remains dependent on the adopted sound speed prior.
The current data do not yet provide a robust determination of a
characteristic dark energy sound speed or compelling evidence for
significant dark energy clustering.

\section{Conclusions}

In this work, we have investigated the clustering properties of dynamical
dark energy using present cosmological observations, while simultaneously
constraining its equation of state evolution.
We adopted the CPL parametrization and treated dark energy perturbations
within the PPF framework, allowing the rest-frame sound speed to vary under
both flat and logarithmic priors, and also considered the maximally clustering
limit $c_s^2=0$.
For the full data combination, the constraints favour the region
$w_0>-1$ and $w_a<0$, while the statistical improvement relative to
$\Lambda$CDM is associated mainly with the freedom in the time evolution
of the equation of state.
By contrast, the dark energy sound speed remains only weakly determined.
The posterior obtained with the flat prior is nearly unconstrained, whereas
the logarithmic prior gives a broad and non-Gaussian distribution with a
tendency toward larger $c_s^2$.
The difference between these two cases shows that the inferred clustering
properties remain sensitive to the adopted prior measure.
Even in the maximally clustering limit $c_s^2=0$, the inferred values of
$H_0$, $\Omega_{\rm m}$, and $S_8$ change only slightly, with no additional
statistical preference for this limit.

Taken together, these results show that current observations constrain the
dynamical evolution of dark energy more effectively than its perturbative
properties.
Allowing the sound speed to vary produces only small changes in the goodness
of fit and does not yield a stable preference for CDE over smooth
$w_0w_a$CDM.
The present data do not yet determine a characteristic dark energy sound
speed or provide compelling evidence for significant dark energy clustering.
Future measurements with improved sensitivity to the growth of structure
and gravitational potentials will be important for reducing the present
uncertainty in the perturbative sector.
Complementary information from weak lensing, galaxy clustering, and
nonlinear structure formation may provide more precise constraints on
low-sound-speed models and help distinguish clustering dark energy from
smooth dynamical dark energy.

\section*{Acknowledgements}

This work was supported by the National SKA Program of China 
(Grants Nos. 2022SKA0110200 and 2022SKA0110203) and National Natural Science Foundation of China (No.12463001). 
This work was also supported by Xiaofeng Yang's ZHISHAN Distinguished Professor startup funding of Henan University.


\section*{Data availability}

All data used in this work are publicly available and are described in the text.


\bibliography{CDE-reference-EPJC}

@article{Riess1998_acceleration,
doi = {10.1086/300499},
url = {https://doi.org/10.1086/300499},
year = {1998},
month = {sep},
publisher = {},
volume = {116},
number = {3},
pages = {1009},
author = {Riess, Adam G. and Filippenko, Alexei V. and Challis, Peter and Clocchiatti, Alejandro and Diercks, Alan and Garnavich, Peter M. and others},
title = {Observational Evidence from Supernovae for an Accelerating Universe and a Cosmological Constant},
journal = {The Astronomical Journal}
}

@article{Perlmutter1999_acceleration,
doi = {10.1086/307221},
url = {https://doi.org/10.1086/307221},
year = {1999},
month = {jun},
publisher = {},
volume = {517},
number = {2},
pages = {565},
author = {Perlmutter, S. and Aldering, G. and Goldhaber, G. and Knop, R. A. and Nugent, P. and Castro, P. G. and others},
title = {Measurements of {$\Omega$} and {$\Lambda$} from 42 High-Redshift Supernovae},
journal = {The Astrophysical Journal}
}

@article{Planck2020_LCDM,
	author = {{Planck Collaboration} and {Aghanim, N.} and {Akrami, Y.} and {Ashdown, M.} and {Aumont, J.} and {Baccigalupi, C.} and {Ballardini, M.} and others},
	title = {Planck 2018 results - VI. Cosmological parameters},
	DOI= "10.1051/0004-6361/201833910",
	url= "https://doi.org/10.1051/0004-6361/201833910",
	journal = {A\&A},
	year = 2020,
	volume = 641,
	pages = "A6",
}

@article{Weinberg1989_CCproblem,
  title = {The cosmological constant problem},
  author = {Weinberg, Steven},
  journal = {Rev. Mod. Phys.},
  volume = {61},
  issue = {1},
  pages = {1--23},
  numpages = {0},
  year = {1989},
  month = {Jan},
  publisher = {American Physical Society},
  doi = {10.1103/RevModPhys.61.1},
  url = {https://link.aps.org/doi/10.1103/RevModPhys.61.1}
}

@ARTICLE{Carroll2001_CCproblem,
       author = {{Carroll}, Sean M.},
        title = "{The Cosmological Constant}",
      journal = {Living Reviews in Relativity},
         year = 2001,
        month = dec,
       volume = {4},
       number = {1},
          eid = {1},
        pages = {1},
          doi = {10.12942/lrr-2001-1},
archivePrefix = {arXiv},
       eprint = {astro-ph/0004075},
 primaryClass = {astro-ph},
       adsurl = {https://ui.adsabs.harvard.edu/abs/2001LRR.....4....1C}
}

@article{PeeblesRatra2003_coincidence,
  title = {The cosmological constant and dark energy},
  author = {Peebles, P. J. E. and Ratra, Bharat},
  journal = {Rev. Mod. Phys.},
  volume = {75},
  issue = {2},
  pages = {559--606},
  numpages = {0},
  year = {2003},
  month = {Apr},
  publisher = {American Physical Society},
  doi = {10.1103/RevModPhys.75.559},
  url = {https://link.aps.org/doi/10.1103/RevModPhys.75.559}
}

@article{Copeland2006_dynamicalDE,
author = {COPELAND, EDMUND J. and SAMI, M. and TSUJIKAWA, SHINJI},
title = {DYNAMICS OF DARK ENERGY},
journal = {International Journal of Modern Physics D},
volume = {15},
number = {11},
pages = {1753-1935},
year = {2006},
doi = {10.1142/S021827180600942X},

URL = {https://doi.org/10.1142/S021827180600942X}
}

@article{WellerLewis2003_DEperturbations,
    author = {Weller, J. and Lewis, A. M.},
    title = {Large-scale cosmic microwave background anisotropies and dark energy},
    journal = {Monthly Notices of the Royal Astronomical Society},
    volume = {346},
    number = {3},
    pages = {987-993},
    year = {2003},
    month = {12},
    issn = {0035-8711},
    doi = {10.1111/j.1365-2966.2003.07144.x},
    url = {https://academic.oup.com/mnras/article-pdf/346/3/987/3054257/346-3-987.pdf},
}

@article{BeanDore2004_DEperturbations,
  title = {Probing dark energy perturbations: The dark energy equation of state and speed of sound as measured by WMAP},
  author = {Bean, Rachel and Dor\'e, Olivier},
  journal = {Phys. Rev. D},
  volume = {69},
  issue = {8},
  pages = {083503},
  numpages = {8},
  year = {2004},
  month = {Apr},
  publisher = {American Physical Society},
  doi = {10.1103/PhysRevD.69.083503},
  url = {https://link.aps.org/doi/10.1103/PhysRevD.69.083503}
}

@article{HuScranton2004_DEclustering,
  title = {Measuring dark energy clustering with CMB-galaxy correlations},
  author = {Hu, Wayne and Scranton, Ryan},
  journal = {Phys. Rev. D},
  volume = {70},
  issue = {12},
  pages = {123002},
  numpages = {8},
  year = {2004},
  month = {Dec},
  publisher = {American Physical Society},
  doi = {10.1103/PhysRevD.70.123002},
  url = {https://link.aps.org/doi/10.1103/PhysRevD.70.123002}
}

@article{Dakin2019_NbodyDE,
doi = {10.1088/1475-7516/2019/08/013},
url = {https://doi.org/10.1088/1475-7516/2019/08/013},
year = {2019},
month = {aug},
publisher = {},
volume = {2019},
number = {08},
pages = {013},
author = {Dakin, Jeppe and Hannestad, Steen and Tram, Thomas and Knabenhans, Mischa and Stadel, Joachim},
title = {Dark energy perturbations in N-body simulations},
journal = {Journal of Cosmology and Astroparticle Physics}
}

@article{Hassani2021_CDEobservables,
    author = {Hassani, Farbod and Adamek, Julian and Kunz, Martin},
    title = {Clustering dark energy imprints on cosmological observables of the gravitational field},
    journal = {Monthly Notices of the Royal Astronomical Society},
    volume = {500},
    number = {4},
    pages = {4514-4529},
    year = {2021},
    month = {02},
    issn = {0035-8711},
    doi = {10.1093/mnras/staa3589},
    url = {https://academic.oup.com/mnras/article-pdf/500/4/4514/34780952/staa3589.pdf},
}

@article{Chegeni2024_Clusternets,
    author = {Chegeni, Amirmohammad and Hassani, Farbod and Vafaei Sadr, Alireza and Khosravi, Nima and Kunz, Martin},
    title = {Clusternets: a deep learning approach to probe clustering dark energy},
    journal = {Monthly Notices of the Royal Astronomical Society},
    volume = {531},
    number = {1},
    pages = {1534-1545},
    year = {2024},
    month = {06},
    issn = {0035-8711},
    doi = {10.1093/mnras/stae1075},
    url = {https://academic.oup.com/mnras/article-pdf/531/1/1534/57908133/stae1075.pdf},
}

@article{NouriZonoz2025_CDEemulator,
    author = {Nouri-Zonoz, Ahmad and Hassani, Farbod and Kunz, Martin},
    title = {k-e{$\mu$}lator: emulating clustering effects of the k-essence dark energy},
    journal = {Monthly Notices of the Royal Astronomical Society},
    volume = {536},
    number = {4},
    pages = {3445-3465},
    year = {2025},
    month = {02},
    issn = {0035-8711},
    doi = {10.1093/mnras/stae2775},
    url = {https://academic.oup.com/mnras/article-pdf/536/4/3445/61268572/stae2775.pdf},
}

@article{Xia2008_DEsoundspeed,
author = {XIA, JUN-QING and CAI, YI-FU and QIU, TAO-TAO and ZHAO, GONG-BO and ZHANG, XINMIN},
title = {CONSTRAINTS ON THE SOUND SPEED OF DYNAMICAL DARK ENERGY},
journal = {International Journal of Modern Physics D},
volume = {17},
number = {08},
pages = {1229-1243},
year = {2008},
doi = {10.1142/S0218271808012784},

URL = {https://doi.org/10.1142/S0218271808012784}
}

@article{Planck2016_DEperturbations,
	author = {{Planck Collaboration} and {Ade, P. A. R.} and {Aghanim, N.} and {Arnaud, M.} and {Ashdown, M.} and {Aumont, J.} and {Baccigalupi, C.} and others},
	title = {Planck 2015 results - XIV. Dark energy and modified gravity},
	DOI= "10.1051/0004-6361/201525814",
	url= "https://doi.org/10.1051/0004-6361/201525814",
	journal = {A\&A},
	year = 2016,
	volume = 594,
	pages = "A14",
}

@article{DESI2025_DR2cosmology,
  title = {DESI DR2 results. II. Measurements of baryon acoustic oscillations and cosmological constraints},
  author = {Abdul Karim, M. and Aguilar, J. and Ahlen, S. and Alam, S. and Allen, L. and Allende Prieto, C. and others},
  collaboration = {DESI Collaboration},
  journal = {Phys. Rev. D},
  volume = {112},
  issue = {8},
  pages = {083515},
  numpages = {40},
  year = {2025},
  month = {Oct},
  publisher = {American Physical Society},
  doi = {10.1103/tr6y-kpc6},
  url = {https://link.aps.org/doi/10.1103/tr6y-kpc6}
}

@article{ChevallierPolarski2001_CPL,
author = {CHEVALLIER, MICHEL and POLARSKI, DAVID},
title = {ACCELERATING UNIVERSES WITH SCALING DARK MATTER},
journal = {International Journal of Modern Physics D},
volume = {10},
number = {02},
pages = {213-223},
year = {2001},
doi = {10.1142/S0218271801000822},

URL = {https://doi.org/10.1142/S0218271801000822}
}

@article{Linder2003_CPL,
  title = {Exploring the Expansion History of the Universe},
  author = {Linder, Eric V.},
  journal = {Phys. Rev. Lett.},
  volume = {90},
  issue = {9},
  pages = {091301},
  numpages = {4},
  year = {2003},
  month = {Mar},
  publisher = {American Physical Society},
  doi = {10.1103/PhysRevLett.90.091301},
  url = {https://link.aps.org/doi/10.1103/PhysRevLett.90.091301}
}

@article{Lodha2025_DESIextended,
  title = {Extended dark energy analysis using DESI DR2 BAO measurements},
  author = {Lodha, K. and Calderon, R. and Matthewson, W. L. and Shafieloo, A. and Ishak, M. and Pan, J. and others},
  collaboration = {DESI Collaboration},
  journal = {Phys. Rev. D},
  volume = {112},
  issue = {8},
  pages = {083511},
  numpages = {27},
  year = {2025},
  month = {Oct},
  publisher = {American Physical Society},
  doi = {10.1103/w4c6-1r5j},
  url = {https://link.aps.org/doi/10.1103/w4c6-1r5j}
}

@ARTICLE{Gu2025_DESIDDE,
       author = {{Gu}, Gan and {Wang}, Xiaoma and {Wang}, Yuting and {Zhao}, Gong-Bo and {Pogosian}, Levon and {Koyama}, Kazuya and others},
        title = "{Dynamical dark energy in light of the DESI DR2 baryonic acoustic oscillations measurements}",
      journal = {Nature Astronomy},
         year = 2025,
        month = dec,
       volume = {9},
        pages = {1879-1889},
          doi = {10.1038/s41550-025-02669-6},
archivePrefix = {arXiv},
       eprint = {2504.06118},
 primaryClass = {astro-ph.CO},
       adsurl = {https://ui.adsabs.harvard.edu/abs/2025NatAs...9.1879G}
}

@article{FangHuLewis2008_PPF,
  title = {Crossing the phantom divide with parametrized post-Friedmann dark energy},
  author = {Fang, Wenjuan and Hu, Wayne and Lewis, Antony},
  journal = {Phys. Rev. D},
  volume = {78},
  issue = {8},
  pages = {087303},
  numpages = {4},
  year = {2008},
  month = {Oct},
  publisher = {American Physical Society},
  doi = {10.1103/PhysRevD.78.087303},
  url = {https://link.aps.org/doi/10.1103/PhysRevD.78.087303}
}

@article{Yang2026_CDEsoundspeed,
title = {Probing the sound speed and clustering of dark energy},
journal = {Science Bulletin},
year = {2026},
issn = {2095-9273},
doi = {https://doi.org/10.1016/j.scib.2026.08.004},
url = {https://www.sciencedirect.com/science/article/pii/S2095927326008704},
author = {Yuhang Yang and Qingqing Wang and Xin Ren and Emmanuel N. Saridakis and Yi-Fu Cai}
}

@article{CortesBatista2025_CDEgrowth,
  title = {Can dark energy explain a high growth index?},
  author = {Cort\^es, \'Icaro B. S. and Batista, Ronaldo C.},
  journal = {Phys. Rev. D},
  volume = {112},
  issue = {4},
  pages = {043532},
  numpages = {13},
  year = {2025},
  month = {Aug},
  publisher = {American Physical Society},
  doi = {10.1103/71jl-gmrn},
  url = {https://link.aps.org/doi/10.1103/71jl-gmrn}
}

@article{KouLewis2026_nullsoundspeed,
doi = {10.1088/1475-7516/2026/01/014},
url = {https://doi.org/10.1088/1475-7516/2026/01/014},
year = {2026},
month = {jan},
publisher = {IOP Publishing},
volume = {2026},
number = {01},
pages = {014},
author = {Kou, Raphaël and Lewis, Antony},
title = {Unified dark fluid with null sound speed as an alternative to phantom dark energy},
journal = {Journal of Cosmology and Astroparticle Physics}
}

@article{FriemanTurnerHuterer2008_DEreview,
   author = "Frieman, Joshua A. and Turner, Michael S. and Huterer, Dragan",
   title = "Dark Energy and the Accelerating Universe", 
   journal= "Annual Review of Astronomy and Astrophysics",
   year = "2008",
   volume = "46",
   number = "Volume 46, 2008",
   pages = "385-432",
   doi = "https://doi.org/10.1146/annurev.astro.46.060407.145243",
   url = "https://www.annualreviews.org/content/journals/10.1146/annurev.astro.46.060407.145243",
   publisher = "Annual Reviews",
   issn = "1545-4282",
   type = "Journal Article",
  }

@article{SaponeKunzAmendola2010_DEclustering,
  title = {Fingerprinting dark energy. II. Weak lensing and galaxy clustering tests},
  author = {Sapone, Domenico and Kunz, Martin and Amendola, Luca},
  journal = {Phys. Rev. D},
  volume = {82},
  issue = {10},
  pages = {103535},
  numpages = {13},
  year = {2010},
  month = {Nov},
  publisher = {American Physical Society},
  doi = {10.1103/PhysRevD.82.103535},
  url = {https://link.aps.org/doi/10.1103/PhysRevD.82.103535}
}

@article{KunzSapone2006_phantomCrossing,
  title = {Crossing the phantom divide},
  author = {Kunz, Martin and Sapone, Domenico},
  journal = {Phys. Rev. D},
  volume = {74},
  issue = {12},
  pages = {123503},
  numpages = {14},
  year = {2006},
  month = {Dec},
  publisher = {American Physical Society},
  doi = {10.1103/PhysRevD.74.123503},
  url = {https://link.aps.org/doi/10.1103/PhysRevD.74.123503}
}

@article{Hu2008_PPF,
  title = {Parametrized post-Friedmann signatures of acceleration in the CMB},
  author = {Hu, Wayne},
  journal = {Phys. Rev. D},
  volume = {77},
  issue = {10},
  pages = {103524},
  numpages = {11},
  year = {2008},
  month = {May},
  publisher = {American Physical Society},
  doi = {10.1103/PhysRevD.77.103524},
  url = {https://link.aps.org/doi/10.1103/PhysRevD.77.103524}
}

@article{TorradoLewis2021_cobaya,
doi = {10.1088/1475-7516/2021/05/057},
url = {https://doi.org/10.1088/1475-7516/2021/05/057},
year = {2021},
month = {may},
publisher = {IOP Publishing},
volume = {2021},
number = {05},
pages = {057},
author = {Torrado, Jesús and Lewis, Antony},
title = {Cobaya: code for Bayesian analysis of hierarchical physical models},
journal = {Journal of Cosmology and Astroparticle Physics}
}

@article{LewisBridle2002_MCMC,
  title = {Cosmological parameters from CMB and other data: A Monte Carlo approach},
  author = {Lewis, Antony and Bridle, Sarah},
  journal = {Phys. Rev. D},
  volume = {66},
  issue = {10},
  pages = {103511},
  numpages = {16},
  year = {2002},
  month = {Nov},
  publisher = {American Physical Society},
  doi = {10.1103/PhysRevD.66.103511},
  url = {https://link.aps.org/doi/10.1103/PhysRevD.66.103511}
}

@article{Lewis2013_MCMC,
  title = {Efficient sampling of fast and slow cosmological parameters},
  author = {Lewis, Antony},
  journal = {Phys. Rev. D},
  volume = {87},
  issue = {10},
  pages = {103529},
  numpages = {11},
  year = {2013},
  month = {May},
  publisher = {American Physical Society},
  doi = {10.1103/PhysRevD.87.103529},
  url = {https://link.aps.org/doi/10.1103/PhysRevD.87.103529}
}

@ARTICLE{Neal2005_MCMC,
       author = {{Neal}, Radford M.},
        title = "{Taking Bigger Metropolis Steps by Dragging Fast Variables}",
      journal = {arXiv Mathematics e-prints},
         year = 2005,
        month = feb,
          eid = {math/0502099},
        pages = {math/0502099},
          doi = {10.48550/arXiv.math/0502099},
archivePrefix = {arXiv},
       eprint = {math/0502099},
 primaryClass = {math.ST},
       adsurl = {https://ui.adsabs.harvard.edu/abs/2005math......2099N}
}

@article{BlasLesgourguesTram2011_class,
doi = {10.1088/1475-7516/2011/07/034},
url = {https://doi.org/10.1088/1475-7516/2011/07/034},
year = {2011},
month = {jul},
publisher = {},
volume = {2011},
number = {07},
pages = {034},
author = {Diego Blas and Julien Lesgourgues and Thomas Tram},
title = {The Cosmic Linear Anisotropy Solving System (CLASS).
 Part II: Approximation schemes},
journal = {Journal of Cosmology and Astroparticle Physics}
}

@ARTICLE{GelmanRubin1992_convergence,
       author = {{Gelman}, Andrew and {Rubin}, Donald B.},
        title = "{Inference from Iterative Simulation Using Multiple Sequences}",
      journal = {Statistical Science},
         year = 1992,
        month = jan,
       volume = {7},
        pages = {457-472},
          doi = {10.1214/ss/1177011136},
       adsurl = {https://ui.adsabs.harvard.edu/abs/1992StaSc...7..457G}
}

@article{Brout2022_PantheonPlus,
doi = {10.3847/1538-4357/ac8e04},
url = {https://doi.org/10.3847/1538-4357/ac8e04},
year = {2022},
month = {oct},
publisher = {The American Astronomical Society},
volume = {938},
number = {2},
pages = {110},
author = {Brout, Dillon and Scolnic, Dan and Popovic, Brodie and Riess, Adam G. and Carr, Anthony and Zuntz, Joe and others},
title = {The Pantheon+ Analysis: Cosmological Constraints},
journal = {The Astrophysical Journal}
}

@ARTICLE{Scolnic2022_PantheonPlus,
       author = {{Scolnic}, Dan and {Brout}, Dillon and {Carr}, Anthony and {Riess}, Adam G. and {Davis}, Tamara M. and {Dwomoh}, Arianna and others},
        title = "{The Pantheon+ Analysis: The Full Data Set and Light-curve Release}",
      journal = {Astrophys. J.},
         year = 2022,
        month = oct,
       volume = {938},
       number = {2},
          eid = {113},
        pages = {113},
          doi = {10.3847/1538-4357/ac8b7a},
archivePrefix = {arXiv},
       eprint = {2112.03863},
 primaryClass = {astro-ph.CO},
       adsurl = {https://ui.adsabs.harvard.edu/abs/2022ApJ...938..113S}
}

@article{Popovic2026_DESDovekie,
    author = {Popovic, B and Shah, P and Kenworthy, W D and Kessler, R and Davis, T M and Goobar, A and others},
    title = {The Dark Energy Survey supernova program: a reanalysis of cosmology results and evidence for evolving dark energy with an updated Type Ia supernova calibration},
    journal = {Monthly Notices of the Royal Astronomical Society},
    volume = {548},
    number = {4},
    pages = {stag632},
    year = {2026},
    month = {06},
    issn = {0035-8711},
    doi = {10.1093/mnras/stag632},
    url = {https://academic.oup.com/mnras/article-pdf/548/4/stag632/68079698/stag632.pdf},
}

@article{Adame2025_DESI,
doi = {10.1088/1475-7516/2025/02/021},
url = {https://doi.org/10.1088/1475-7516/2025/02/021},
year = {2025},
month = {feb},
publisher = {IOP Publishing},
volume = {2025},
number = {02},
pages = {021},
author = {Adame, A.G. and Aguilar, J. and Ahlen, S. and Alam, S. and Alexander, D.M. and Alvarez, M. and others},
title = {DESI 2024 VI:  cosmological constraints from the measurements of baryon acoustic oscillations},
journal = {Journal of Cosmology and Astroparticle Physics}
}

@article{AbdulKarim2025Lya_DESI,
  title = {DESI DR2 results. I. Baryon acoustic oscillations from the Lyman alpha forest},
  author = {Abdul Karim, M. and Aguilar, J. and Ahlen, S. and Allende Prieto, C. and Alves, O. and Anand, A. and others},
  collaboration = {DESI Collaboration},
  journal = {Phys. Rev. D},
  volume = {112},
  issue = {8},
  pages = {083514},
  numpages = {28},
  year = {2025},
  month = {Oct},
  publisher = {American Physical Society},
  doi = {10.1103/2wwn-xjm5},
  url = {https://link.aps.org/doi/10.1103/2wwn-xjm5}
}

@article{Elbers2025_DESI,
  title = {Constraints on neutrino physics from DESI DR2 BAO and DR1 full shape},
  author = {Elbers, W. and Aviles, A. and Noriega, H. E. and Chebat, D. and Menegas, A. and Frenk, C. S. and others},
  collaboration = {DESI Collaboration},
  journal = {Phys. Rev. D},
  volume = {112},
  issue = {8},
  pages = {083513},
  numpages = {33},
  year = {2025},
  month = {Oct},
  publisher = {American Physical Society},
  doi = {10.1103/w9pk-xsk7},
  url = {https://link.aps.org/doi/10.1103/w9pk-xsk7}
}

@article{Planck2020_CMBLikelihood,
	author = {{Planck Collaboration} and {Aghanim, N.} and {Akrami, Y.} and {Ashdown, M.} and {Aumont, J.} and {Baccigalupi, C.} and {Ballardini, M.} and others},
	title = {Planck 2018 results - V. CMB power spectra and likelihoods},
	DOI= "10.1051/0004-6361/201936386",
	url= "https://doi.org/10.1051/0004-6361/201936386",
	journal = {A\&A},
	year = 2020,
	volume = 641,
	pages = "A5",
}

@article{Rosenberg2022_NPIPECamSpec,
    author = {Rosenberg, Erik and Gratton, Steven and Efstathiou, George},
    title = {CMB power spectra and cosmological parameters from Planck PR4 with CamSpec},
    journal = {Monthly Notices of the Royal Astronomical Society},
    volume = {517},
    number = {3},
    pages = {4620-4636},
    year = {2022},
    month = {12},
    issn = {0035-8711},
    doi = {10.1093/mnras/stac2744},
    url = {https://academic.oup.com/mnras/article-pdf/517/3/4620/46782205/stac2744.pdf},
}

@article{Qu2024_ACTDR6Lensing,
doi = {10.3847/1538-4357/acfe06},
url = {https://doi.org/10.3847/1538-4357/acfe06},
year = {2024},
month = {feb},
publisher = {The American Astronomical Society},
volume = {962},
number = {2},
pages = {112},
author = {Qu, Frank J. and Sherwin, Blake D. and Madhavacheril, Mathew S. and Han, Dongwon and Crowley, Kevin T. and Abril-Cabezas, Irene and others},
title = {The Atacama Cosmology Telescope: A Measurement of the DR6 CMB Lensing Power Spectrum and Its Implications for Structure Growth},
journal = {The Astrophysical Journal}
}

@article{Madhavacheril2024_ACTDR6Lensing,
doi = {10.3847/1538-4357/acff5f},
url = {https://doi.org/10.3847/1538-4357/acff5f},
year = {2024},
month = {feb},
publisher = {The American Astronomical Society},
volume = {962},
number = {2},
pages = {113},
author = {Madhavacheril, Mathew S. and Qu, Frank J. and Sherwin, Blake D. and MacCrann, Niall and Li, Yaqiong and Abril-Cabezas, Irene and others},
title = {The Atacama Cosmology Telescope: DR6 Gravitational Lensing Map and Cosmological Parameters},
journal = {The Astrophysical Journal}
}

@article{Carron2022_PlanckPR4Lensing,
doi = {10.1088/1475-7516/2022/09/039},
url = {https://doi.org/10.1088/1475-7516/2022/09/039},
year = {2022},
month = {sep},
publisher = {IOP Publishing},
volume = {2022},
number = {09},
pages = {039},
author = {Carron, Julien and Mirmelstein, Mark and Lewis, Antony},
title = {CMB lensing from Planck PR4 maps},
journal = {Journal of Cosmology and Astroparticle Physics}
}

@article{JimenezLoeb2002_CC,
doi = {10.1086/340549},
url = {https://doi.org/10.1086/340549},
year = {2002},
month = {jul},
publisher = {},
volume = {573},
number = {1},
pages = {37},
author = {Jimenez, Raul and Loeb, Abraham},
title = {Constraining Cosmological Parameters Based on Relative Galaxy Ages},
journal = {The Astrophysical Journal}
}

@article{Moresco2012_CC,
doi = {10.1088/1475-7516/2012/08/006},
url = {https://doi.org/10.1088/1475-7516/2012/08/006},
year = {2012},
month = {aug},
publisher = {},
volume = {2012},
number = {08},
pages = {006},
author = {M. Moresco and A. Cimatti and R. Jimenez and L. Pozzetti and G. Zamorani and M. Bolzonella and others},
title = {Improved constraints on the expansion rate of the Universe
 up to {$z\sim 1.1$} from the spectroscopic evolution of cosmic chronometers},
journal = {Journal of Cosmology and Astroparticle Physics}
}

@article{Moresco2015_CC,
    author = {Moresco, Michele},
    title = {Raising the bar: new constraints on the Hubble parameter with cosmic chronometers at {$z\sim 2$}},
    journal = {Monthly Notices of the Royal Astronomical Society: Letters},
    volume = {450},
    number = {1},
    pages = {L16-L20},
    year = {2015},
    month = {06},
    issn = {1745-3925},
    doi = {10.1093/mnrasl/slv037},
    url = {https://academic.oup.com/mnrasl/article-pdf/450/1/L16/54653923/mnrasl_450_1_l16.pdf},
}

@article{Moresco2016_CC,
doi = {10.1088/1475-7516/2016/05/014},
url = {https://doi.org/10.1088/1475-7516/2016/05/014},
year = {2016},
month = {may},
publisher = {},
volume = {2016},
number = {05},
pages = {014},
author = {Moresco, Michele and Pozzetti, Lucia and Cimatti, Andrea and Jimenez, Raul and Maraston, Claudia and Verde, Licia and Thomas, Daniel and Citro, Annalisa and Tojeiro, Rita and Wilkinson, David},
title = {A 6\% measurement of the Hubble parameter at {$z\sim 0.45$}: direct evidence of the epoch of cosmic re-acceleration},
journal = {Journal of Cosmology and Astroparticle Physics}
}

@article{Abedin2025_CC34,
    author = {Abedin, Mazaharul and Wang, Guo-Jian and Ma, Yin-Zhe and Pan, Supriya},
    title = {In search of an interaction in the dark sector through Gaussian process and ANN approaches},
    journal = {Monthly Notices of the Royal Astronomical Society},
    volume = {540},
    number = {3},
    pages = {2253-2268},
    year = {2025},
    month = {07},
    issn = {0035-8711},
    doi = {10.1093/mnras/staf762},
    url = {https://academic.oup.com/mnras/article-pdf/540/3/2253/63129605/staf762.pdf},
}

@article{Moresco2020_CCovariance,
doi = {10.3847/1538-4357/ab9eb0},
url = {https://doi.org/10.3847/1538-4357/ab9eb0},
year = {2020},
month = {jul},
publisher = {The American Astronomical Society},
volume = {898},
number = {1},
pages = {82},
author = {Moresco, Michele and Jimenez, Raul and Verde, Licia and Cimatti, Andrea and Pozzetti, Lucia},
title = {Setting the Stage for Cosmic Chronometers. II. Impact of Stellar Population Synthesis Models Systematics and Full Covariance Matrix},
journal = {The Astrophysical Journal}
}

@ARTICLE{Kavya2025_CC,
       author = {{Kavya}, N.~S. and {Swagat Mishra}, Sai and {Sahoo}, P.~K.},
        title = "{f(Q) gravity as a possible resolution of the H$_{0}$ and S$_{8}$ tensions with DESI DR2}",
      journal = {Scientific Reports},
         year = 2025,
        month = oct,
       volume = {15},
       number = {1},
          eid = {36504},
        pages = {36504},
          doi = {10.1038/s41598-025-23502-0},
       adsurl = {https://ui.adsabs.harvard.edu/abs/2025NatSR..1536504K}
}

@ARTICLE{Mishra2026_CC,
       author = {{Mishra}, Sai Swagat and {Bhoi}, Soumya Kanta and {Sahoo}, P.~K.},
        title = "{Exploring late-time cosmic acceleration in VCDM cosmology}",
      journal = {European Physical Journal C},
         year = 2026,
        month = feb,
       volume = {86},
       number = {2},
          eid = {192},
        pages = {192},
          doi = {10.1140/epjc/s10052-026-15453-1},
archivePrefix = {arXiv},
       eprint = {2603.27178},
 primaryClass = {astro-ph.CO},
       adsurl = {https://ui.adsabs.harvard.edu/abs/2026EPJC...86..192M}
}

@article{Tutusaus2023_Weyl,
  title = {Combining gravitational lensing and gravitational redshift to measure the anisotropic stress with future galaxy surveys},
  author = {Tutusaus, Isaac and Sobral Blanco, Daniel and Bonvin, Camille},
  journal = {Phys. Rev. D},
  volume = {107},
  issue = {8},
  pages = {083526},
  numpages = {15},
  year = {2023},
  month = {Apr},
  publisher = {American Physical Society},
  doi = {10.1103/PhysRevD.107.083526},
  url = {https://link.aps.org/doi/10.1103/PhysRevD.107.083526}
}

@article{Tutusaus2024_Weyl,
    author = "Tutusaus, Isaac and Bonvin, Camille and Grimm, Nastassia",
    title = "{Measurement of the Weyl potential evolution from the first three years of dark energy survey data}",
    eprint = "2312.06434",
    archivePrefix = "arXiv",
    primaryClass = "astro-ph.CO",
    doi = "10.1038/s41467-024-53363-6",
    journal = "Nature Commun.",
    volume = "15",
    number = "1",
    pages = "9295",
    year = "2024"
}

@article{Grimm2024_EG,
  title = {Testing General Relativity through the ${E}_{G}$ Statistic Using the Weyl Potential and Galaxy Velocities},
  author = {Grimm, Nastassia and Bonvin, Camille and Tutusaus, Isaac},
  journal = {Phys. Rev. Lett.},
  volume = {133},
  issue = {21},
  pages = {211004},
  numpages = {6},
  year = {2024},
  month = {Nov},
  publisher = {American Physical Society},
  doi = {10.1103/PhysRevLett.133.211004},
  url = {https://link.aps.org/doi/10.1103/PhysRevLett.133.211004}
}

@ARTICLE{Akaike1974_AIC,
  author={Akaike, H.},
  journal={IEEE Transactions on Automatic Control}, 
  title={A new look at the statistical model identification}, 
  year={1974},
  volume={19},
  number={6},
  pages={716-723},
  doi={10.1109/TAC.1974.1100705}}

@article{Spiegelhalter2002_DIC,
    author = {Spiegelhalter, David J. and Best, Nicola G. and Carlin, Bradley P. and Van Der Linde, Angelika},
    title = {Bayesian Measures of Model Complexity and Fit},
    journal = {Journal of the Royal Statistical Society Series B: Statistical Methodology},
    volume = {64},
    number = {4},
    pages = {583-639},
    year = {2002},
    month = {10},
    issn = {1369-7412},
    doi = {10.1111/1467-9868.00353},
    url = {https://academic.oup.com/jrsssb/article-pdf/64/4/583/49723641/jrsssb_64_4_583.pdf},
}

@article{Liddle2007_DIC,
    author = {Liddle, Andrew R.},
    title = {Information criteria for astrophysical model selection},
    journal = {Monthly Notices of the Royal Astronomical Society: Letters},
    volume = {377},
    number = {1},
    pages = {L74-L78},
    year = {2007},
    month = {05},
    issn = {1745-3925},
    doi = {10.1111/j.1745-3933.2007.00306.x},
    url = {https://academic.oup.com/mnrasl/article-pdf/377/1/L74/54686908/mnrasl_377_1_l74.pdf},
}

\end{document}